\documentclass{aa}  

\usepackage{txfonts}
\usepackage{amsmath}
\usepackage{amssymb}
\usepackage{mathrsfs}
\usepackage{courier}
\usepackage{titlesec}
\usepackage{graphicx}
\usepackage{float}
\usepackage{fancyvrb}
\usepackage{caption}
\usepackage{xcolor}
\usepackage{placeins}
\usepackage{caption,subcaption}
\usepackage{geometry}
\usepackage{siunitx}
\usepackage{pdflscape}
\usepackage{upgreek}
\usepackage{hyperref}
\hypersetup{colorlinks=true, citecolor=blue}
\DeclareFontEncoding{LS1}{}{}
\DeclareFontSubstitution{LS1}{stix}{m}{n}
\DeclareSymbolFont{symbols4}{LS1}{stixbb}{m}{it}
\DeclareMathSymbol{\hexagonblack}   {\mathord}{symbols4}{"DE}
\DeclareMathSymbol{\pentagonblack}   {\mathord}{symbols4}{"DA}

\begin{document} 

   \title{JWST and ALMA constraints on the star-formation histories and dust attenuation of galaxies at z $\sim$ 8}
   
   \titlerunning{z $\sim $ 8 galaxies with JWST and ALMA}
   
   \author{L.-M. Seillé
          \inst{1}
          \and
          V. Buat\inst{1}
          \and
          Y. Roehlly\inst{1}
          }

   \institute{Aix Marseille Univ, CNRS, CNES, LAM, Marseille, France\\
              \email{lisemarie.seille@hotmail.fr}
        }

   \date{}

 \abstract
   {Recent JWST observations have revealed a diverse population of galaxies within the first few hundred million years of cosmic history, including systems with significant dust attenuation and potentially intense star-formation activity. However, deriving robust physical properties at these redshifts remains challenging because of strong degeneracies between dust attenuation, stellar populations, and star-formation histories (SFHs), especially when relying on ultraviolet (UV)-optical observations alone.}
   {We investigate the impact of far-infrared (FIR) constraints, SFH assumptions, and stellar population models on the inferred physical properties of four galaxies at $z\sim8$ and explore the shape of their dust attenuation curves.}
   {We performed spectral energy distribution (SED) fitting with the Code Investigating GALaxy Emission (CIGALE) by combining JWST and ALMA observations. We explored Bruzual \& Charlot (2003, BC03) and Binary Population and Spectral Synthesis (BPASS) stellar population synthesis models, delayed and non-parametric SFHs, and a Charlot \& Fall dust attenuation prescription. We further investigated the relation between the attenuation-curve slope, characterised by the posterior distribution of the ratio of far-ultraviolet (FUV) to V-band attenuation \(A_{\mathrm{FUV}}/A_V\), and the V-band attenuation.}
   {The inclusion of FIR constraints generally leads to lower attenuation and more moderate recent star-formation rates (SFRs), with the strongest impact on YD4 and YD7. The choice of stellar population model has a limited impact, whereas the assumed SFH introduces larger variations in stellar masses and SFRs. Dust attenuation remains comparatively stable, with attenuation-curve slopes broadly consistent between the two SFH prescriptions within their uncertainties. We find a tendency for steeper attenuation curves to be associated with lower $A_V$ for both SFH prescriptions. Within the adopted modelling framework, the mean attenuation curves lie systematically below the diffuse interstellar medium component of the Charlot \& Fall attenuation law at wavelengths longer than the V band.}
   {}


\maketitle
\ifdefined\nolinenumbers
    \nolinenumbers
\fi

\section{Introduction}

Understanding the formation and evolution of galaxies during the epoch of re-ionisation (hereafter EoR), which is thought to have ended around z $\sim$ 5.5--6 \citep{bosman}, is one of the main challenges in modern observational astrophysics. At z $\sim$ 8, less than $\sim$ 700 Myr after the Big Bang, galaxies rapidly assemble their first generations of stars and produce ionising photons that contribute to the re-ionisation of the intergalactic medium \citep[IGM;][]{robertson_15, dayal, robertson_22, ferrara}. Characterising the stellar populations, star-formation rates (SFRs), dust content, and metal enrichment of these early galaxies is therefore important to understand their evolution and their contribution to cosmic re-ionisation.

The launch of the James Webb Space Telescope (JWST) has provided access to rest-frame ultraviolet (UV)-optical photometry and spectroscopy for galaxies at $z>8$ with unprecedented depth and resolution \citep[e.g.][]{naidu, finkelstein, curtis, harikane, tacchella, castellano}. Observations with the JWST Near Infrared Camera (NIRCam) and Near Infrared Spectrograph (NIRSpec) provide measurements of nebular emission lines, such as [O III], H$\beta$, and [O II], as well as continuum features such as the Balmer break. These observations provide new constraints on stellar ages, metallicities, and star-formation histories (SFHs) at these redshifts \citep[e.g.][]{rieke_23, carniani}. However, deriving physical properties from these observations remains difficult. In particular, spectral energy distribution (SED) fitting based only on UV-optical data is affected by degeneracies between stellar populations, dust attenuation, and SFHs. These degeneracies can lead to broad probability distributions and make the results sensitive to the adopted modelling assumptions \citep{conroy, topping, papovich_23}. In particular, the choice of SFH parametrisation and dust attenuation prescription can significantly affect the inferred stellar masses, SFRs, and stellar ages, as demonstrated by previous studies \citep[e.g.][]{leja19, markov23, harvey}.

A major limitation of UV-optical observations is that they do not directly constrain the dust-obscured component of star formation. In this context, observations from the Atacama Large Millimeter/submillimeter Array (ALMA) provide an additional constraint by tracing the rest-frame far-infrared (FIR) emission produced by dust-reprocessed stellar light \citep[e.g.][]{inoue_16, laporte, hashimoto}. Even non-detections can provide upper limits on the infrared luminosity and dust mass and therefore constrain the obscured fraction of star formation \citep{bouwens, sommovigo_22}. Recent deep ALMA and Northern Extended Millimeter Array (NOEMA) observations of galaxies at z > 8 further illustrate the difficulty of detecting dust continuum emission at these early epochs \citep{bakx26}. Simulations also show that galaxies at high redshift may have warmer dust and more compact star-forming regions than their lower-redshift counterparts, which can affect the interpretation of dust luminosities, SFRs, and stellar masses \citep[e.g.][]{behrens, sommovigo, cochrane, vijayan}. By constraining the energy balance between the stellar light absorbed by dust and its thermal re-emission, FIR observations can reduce some of the degeneracies present when using UV-optical data alone \citep[e.g.][]{dacunha, boquien19, ciesla_24}.

Several studies have shown that adding FIR constraints improves the determination of dust attenuation and obscured star formation, particularly for galaxies with moderate to high attenuation \citep[e.g.][]{buat14, ciesla, lofaro, buat19}. However, the effect depends on the amount of obscured star formation, the available observations, and the assumptions used to model the SED \citep[e.g.][]{boquien19, topping24, whitler}. FIR data can also affect the inferred stellar masses and recent SFRs, although the amplitude of these changes depends on the attenuation regime and the adopted SFH. Such analyses remain relatively limited at $z\sim8$, where only a small number of galaxies have deep JWST photometry and spectroscopy combined with ALMA observations \citep[e.g.][]{fujimoto, witstok}. It is therefore useful to test how much FIR observations change the physical properties derived from SED fitting at these redshifts.

Dust attenuation curves provide another way to investigate the relation between dust and stellar populations. Their shape depends on both the intrinsic properties of dust grains and the spatial distribution of dust relative to stars. Recent JWST observations have revealed a diversity of attenuation-curve shapes at high redshift, including variations in their UV slopes and the presence of the 2175 Å bump in some galaxies \citep[e.g.][]{markov25, shivaei25}.

In this paper, we investigate the effect of including ALMA FIR observations in the SED fitting of four spectroscopically confirmed galaxies at $z\sim8$. We combined JWST/NIRCam photometry, JWST/NIRSpec spectroscopy, and ALMA continuum observations to study how the additional FIR constraints affect the derived physical properties.

We first compare SED fits obtained with and without FIR information. We then investigate the effect of the assumed SFH by comparing a delayed SFH with a non-parametric prescription. We also compare the Bruzual \& Charlot (2003, BC03) and Binary Population and Spectral Synthesis (BPASS) stellar population synthesis (SPS) models. We use these comparisons to quantify the effect of the observational data and modelling assumptions on the inferred stellar masses, SFRs, and dust attenuation.

Finally, we investigate the attenuation curves obtained from the different SED fits. We use the ratio $A_{\mathrm{FUV}}/A_V$ to characterise the relative attenuation between the far-ultraviolet (FUV) and $V$ bands and study its relation with $A_V$. We compare the resulting attenuation properties with previous observational studies and with radiative-transfer simulations.

This paper is organised as follows. The selection of the sample is presented in Section 2. Section 3 describes the SED-fitting procedure and the adopted modelling assumptions, including the SFH and SPS prescriptions. Section 4 presents the results obtained when changing the data and modelling assumptions. Section 5 investigates the dust attenuation curves and Section 6 compares our results with previous studies. We adopted a cosmology with $H_0 = 70$ km/s/Mpc, $\Omega_\Lambda = 0.7$, and $\Omega_m = 0.3$.

\section{Data and sample\label{sec:data}}

Our sample consists of four galaxies at $z\sim8$ for which JWST photometry and spectroscopy can be combined with ALMA continuum observations. The sample includes three galaxies, YD1 ($z=7.88$), YD4 ($z=7.87$), and YD7 ($z=7.87$), located in the A2744-z7p9OD overdensity \citep{hashimoto}, and Y1 at $z=8.31$, which was spectroscopically confirmed through the detection of the [O III] 88 $\mu$m and [C II] 158 $\mu$m lines \citep{tamura, bakx}. YD1, YD4, and YD7 are gravitationally lensed by the Abell 2744 cluster, with a magnification factor of $\mu=2.0$, while Y1 is located behind the MACS J0416.1-2403 cluster, with $\mu=1.2$.

We used JWST/NIRCam photometry in the F115W, F150W, F200W, F277W, F356W, F410M, and F444W filters \citep{hashimoto, ma}. The NIRCam data for YD1, YD4, and YD7 are part of the JWST Ultradeep NIRSpec and NIRCam ObserVations before the Epoch of Reionization (UNCOVER) survey (PI: Labbe \& Bezanson; \cite{labbe}). These measurements were obtained from the A2744 field mosaics, corrected for aperture losses, and calibrated following \cite{bagley} and \cite{perez}. The photometric uncertainties included the contribution from correlated noise and were estimated using random apertures placed in empty regions of the mosaics. A detailed description of the measurements is given in \cite{hashimoto}.

For Y1, we used photometric data from the JWST Guaranteed Time Observations (GTO) programme Prime Extragalactic Areas for Reionization and Lensing Science (PEARLS; PI: R. Windhorst; \cite{windhorst}). The data reduction and photometry followed \cite{yan}, including a careful background subtraction to limit contamination from neighbouring sources.

We included photometry from the Wide Field Camera 3 (WFC3) on board the Hubble Space Telescope (HST) in the F125W, F140W, and F160W filters for the four galaxies. The measurements for Y1 were taken from \cite{ma}, while those for YD1, YD4, and YD7 were kindly provided by Hashimoto \& Fudamoto (private communication) and complement the dataset presented in \cite{hashimoto}.

We also included ALMA Band 6 continuum observations at 1.1--1.4 mm. The measurements for YD1, YD4, and YD7 were taken from \cite{hashimoto}, while the measurement for Y1 was taken from \cite{bakx}.

YD1, YD4, and YD7 were observed with the NIRSpec integral field spectroscopy (IFS) mode as part of the JWST Cycle 1 General Observer (GO) programme \#1840, \cite{boker}. The observations were obtained with the G395H/F290LP grating/filter configuration, providing a spectral resolution of $R\sim2700$. The reduction and processing of the data cube are described in \cite{hashimoto}. Two rest-frame optical emission lines, [O III]4959 and [O III]5007, were detected. We used only the stronger [O III]5007 line in the SED fitting because of the limited signal-to-noise ratio of the [O III]4959 line.

Y1 was observed spectroscopically with JWST/NIRCam in wide-field slitless spectroscopy (WFSS) mode. The observations provided detections of the [O III]4959, [O III]5007, and [O II]3727 emission lines. The corresponding fluxes were taken from \cite{ma}. The continuum level was estimated following \cite{kashino} by simultaneously fitting the continuum and emission lines.

The photometric and spectroscopic measurements were included in the SED fitting following the procedure described in \cite{seille24}. The complete dataset used in the analysis is summarised in Table \ref{sample_charac}.

\section{Methods\label{sec:SED-fitting}}

To fit the SEDs from the combination of broadband photometry and spectroscopic measurements, we used the version 2025.0 of the Code Investigating GALaxy Emission (CIGALE) modelling software \citep{boquien19}. CIGALE uses a modular approach in which each component describes a different physical process, including the SFH, SPS, nebular emission, dust attenuation, and dust re-emission. The code also conserves the energy balance between the stellar and nebular emission absorbed by dust and the corresponding dust re-emission. Nebular emission is computed from the ionising radiation produced by young stellar populations and includes both emission lines and nebular continuum.

The photometric and spectroscopic data were fitted simultaneously. In particular, the observed equivalent widths (EWs) of the emission lines ([O III] and [O II]) were included in the likelihood together with the broadband photometry. This provided additional constraints on the young stellar populations and on the attenuation. The different modules used in our analysis and their input parameter values are summarised in Table \ref{SED_param}.

The SFH describes the temporal evolution of the star-formation activity. We considered two different prescriptions. First, we used a delayed SFH described by

\begin{equation}
\mathrm{SFR}(t) \propto t \times \exp(-t/\tau),
\end{equation}

where $\tau$ is the characteristic timescale of the star-formation activity. This underlying SFH is complemented by a recent burst component, parametrised by its age ($\mathrm{age}*{\mathrm{burst}}$) and mass fraction ($f*{\mathrm{burst}}$). This allows a recent increase in the star-formation activity to be added to the delayed component.

Second, we used a non-parametric SFH, referred to as Nlevels hereafter. This implementation is based on the model proposed by \cite{tacchella} and implemented in CIGALE by \cite{ciesla23}. The SFR is allowed to vary between a set of discrete time bins. Non-parametric SFHs are often regularised using continuity or smoothness priors, which limit strong variations in the SFR between consecutive bins \citep{leja19}. In the Nlevels implementation used here, no such prior is imposed on the continuity between adjacent bins. The SFR can therefore vary more freely between the different time bins, allowing bursty and rapidly varying SFHs to be reproduced. This implementation has been shown to recover a broad range of realistic SFHs in simulated high-redshift galaxies \citep{ciesla_25}. We used these two prescriptions to investigate how the assumed SFH affects the physical properties derived from the SED fitting.

The two SFH prescriptions differ in their number of parameters and in the way their shapes are explored. The delayed SFH is described by four variable parameters: the age and e-folding timescale of the main stellar population, and the age and mass fraction of the recent burst. The Nlevels prescription divides the SFH into eight time bins, corresponding to seven independent relative SFR levels once the overall normalisation is excluded. In our implementation, however, these levels are not fitted as independent continuous parameters. Instead, we explored a library of 1,000 SFHs generated from different random seeds. The overall SED normalisation is determined separately during the fitting procedure. Seven additional variable parameters describe the stellar populations, nebular emission, and dust attenuation, resulting in a total of eleven variable grid parameters for the delayed SFH, excluding the overall SED normalisation.

The stellar population synthesis model determines the stellar spectrum and the ionising photon budget. We considered two models. The first is the \cite{bruzual} model. The second is the BPASS model \citep{eldridge, stanway}, which includes binary stellar evolution. Binary interactions produce a harder and more extended ionising radiation field and can therefore affect both the nebular emission and the inferred stellar populations, particularly at low metallicity. BPASS models have been used to reproduce UV-optical photometry combined with spectroscopy in high-redshift galaxies \citep[e.g.][]{larson, bolamperti, rezaee, tacchella, lecroq}. For both models, we adopted a \cite{chabrier} initial mass function (IMF) and allowed the stellar metallicity to vary.

Nebular emission provides additional constraints on the youngest stellar populations. CIGALE computes the nebular emission using CLOUDY 17.01 \citep{ferland98, ferland17}, with the configuration described in \cite{villa} and \cite{theule}. Since our spectroscopic constraints mainly come from oxygen emission lines, we allowed the ionisation parameter (\(\log U\)) and the gas-phase metallicity (\(Z_{\mathrm{gas}}\)) to vary \citep{theule, burgarella}. Preliminary tests including lower gas metallicities resulted in poorer fits to the observations. Since this parameter is not well constrained by the available data, we restricted the final grid to \(Z_{\mathrm{gas}}=0.005,\ 0.011,\) and \(0.02\) to limit the number of models. The stellar and nebular metallicities were treated independently, without imposing \(Z_\star=Z_{\mathrm{gas}}\).

The CLOUDY nebular emission grids are computed assuming an ionising spectrum produced by a constant SFH over 10 Myr, using either BC03 or BPASS stellar population models. The nebular line and continuum emission are then scaled according to the number of ionising photons produced by the stellar populations corresponding to each fitted SFH. Therefore, while the normalisation of the nebular emission is consistent with the adopted SFH, the relative line intensities remain based on the ionising spectrum assumed when computing the CLOUDY grids.

We modelled the EWs of the emission lines to reproduce the measurements described in \cite{fernandez_24} and \cite{seille24}. For each line, the continuum is defined on both sides of the line and subtracted to estimate the EW, following the same procedure as for the NIRSpec measurements. We therefore used the same definition for the observed and modelled EWs.

We modelled dust attenuation using a modified \cite{charlot} prescription (CF00 hereafter). In this model, stars younger than 10 Myr are attenuated both by their birth clouds (BCs) and by the diffuse interstellar medium (ISM), while older stars are affected only by the ISM. The attenuation therefore differs between young and older stellar populations through two power-law components. 

\begin{figure}
\begin{minipage}{.5\linewidth}
  \centering
  \includegraphics[width=0.9\textwidth]{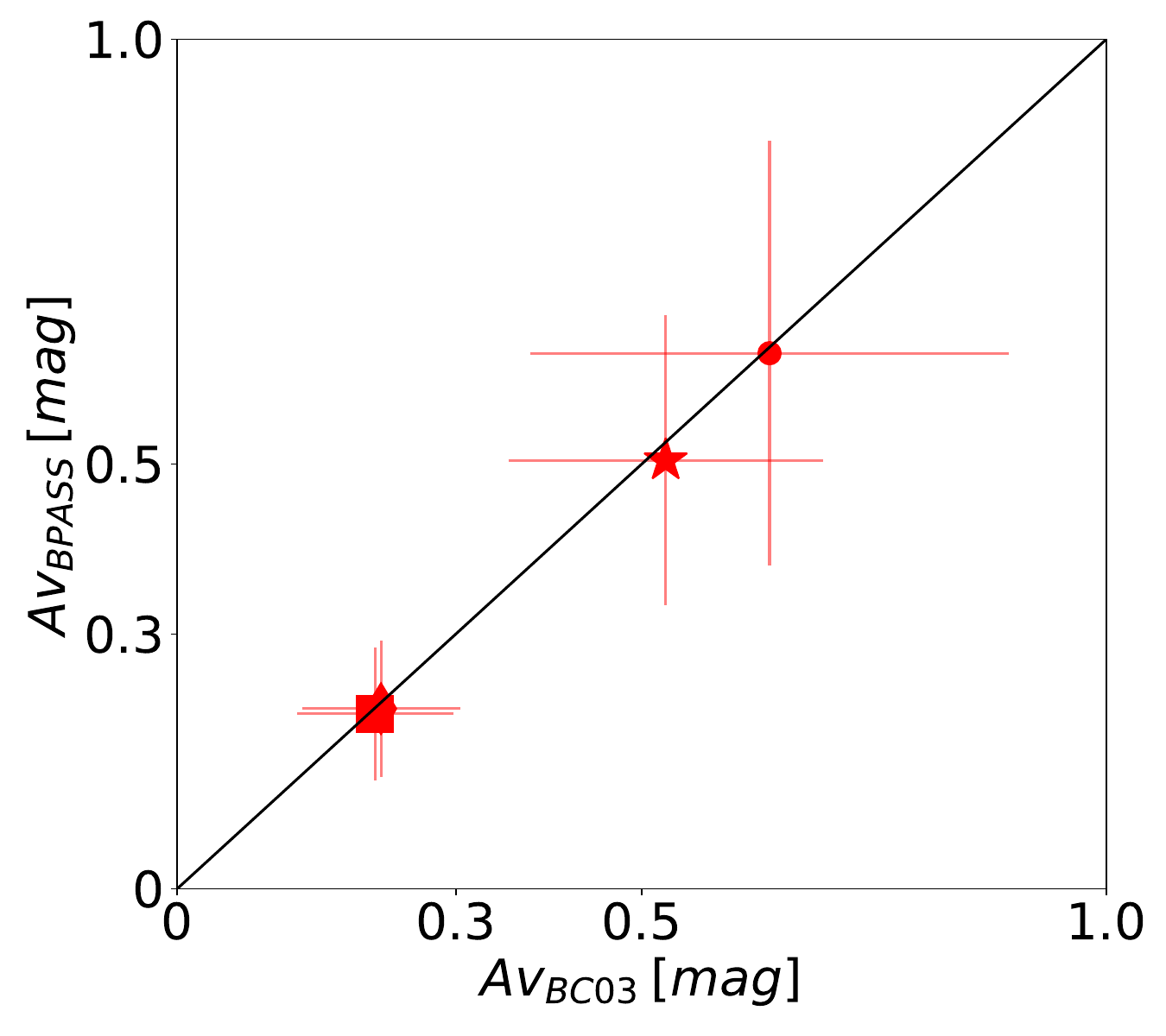}
\end{minipage}%
\begin{minipage}{.5\linewidth}
  \centering
  \includegraphics[width=0.9\textwidth]{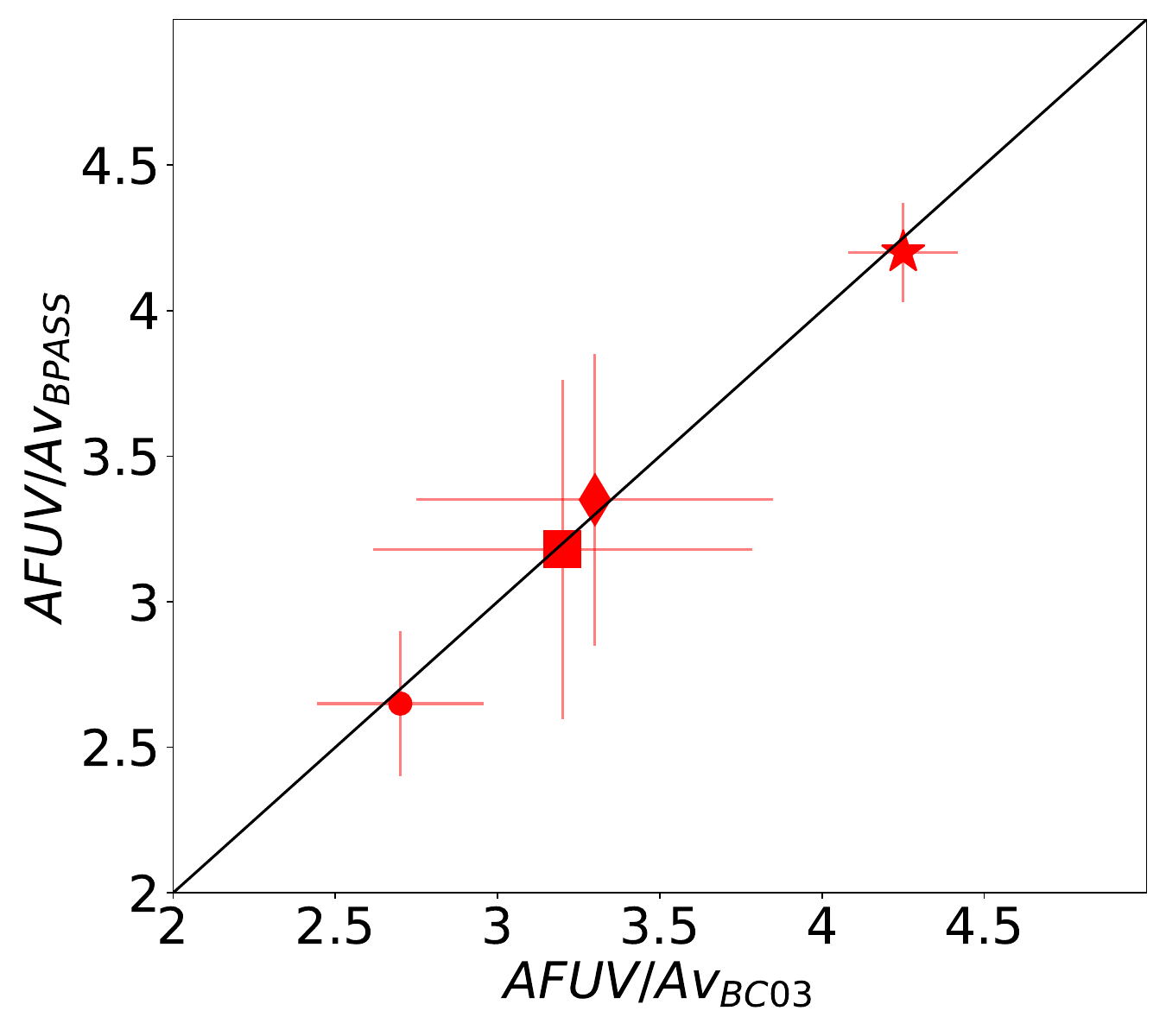}
\end{minipage}
\begin{minipage}{.49\linewidth}
  \centering
  \includegraphics[width=0.9\textwidth]{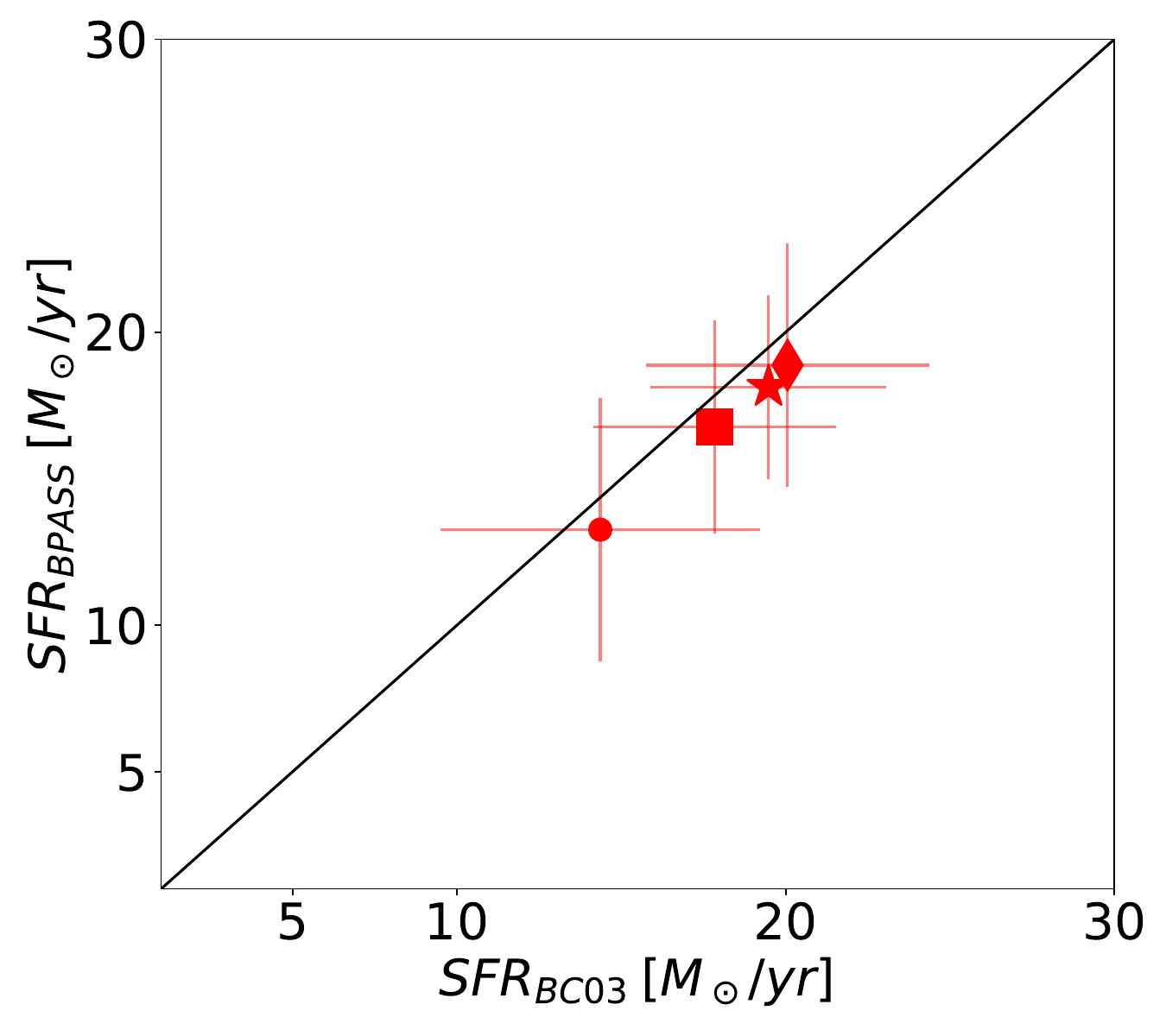}
\end{minipage}
\begin{minipage}{.49\linewidth}
  \centering
  \includegraphics[width=0.9\textwidth]{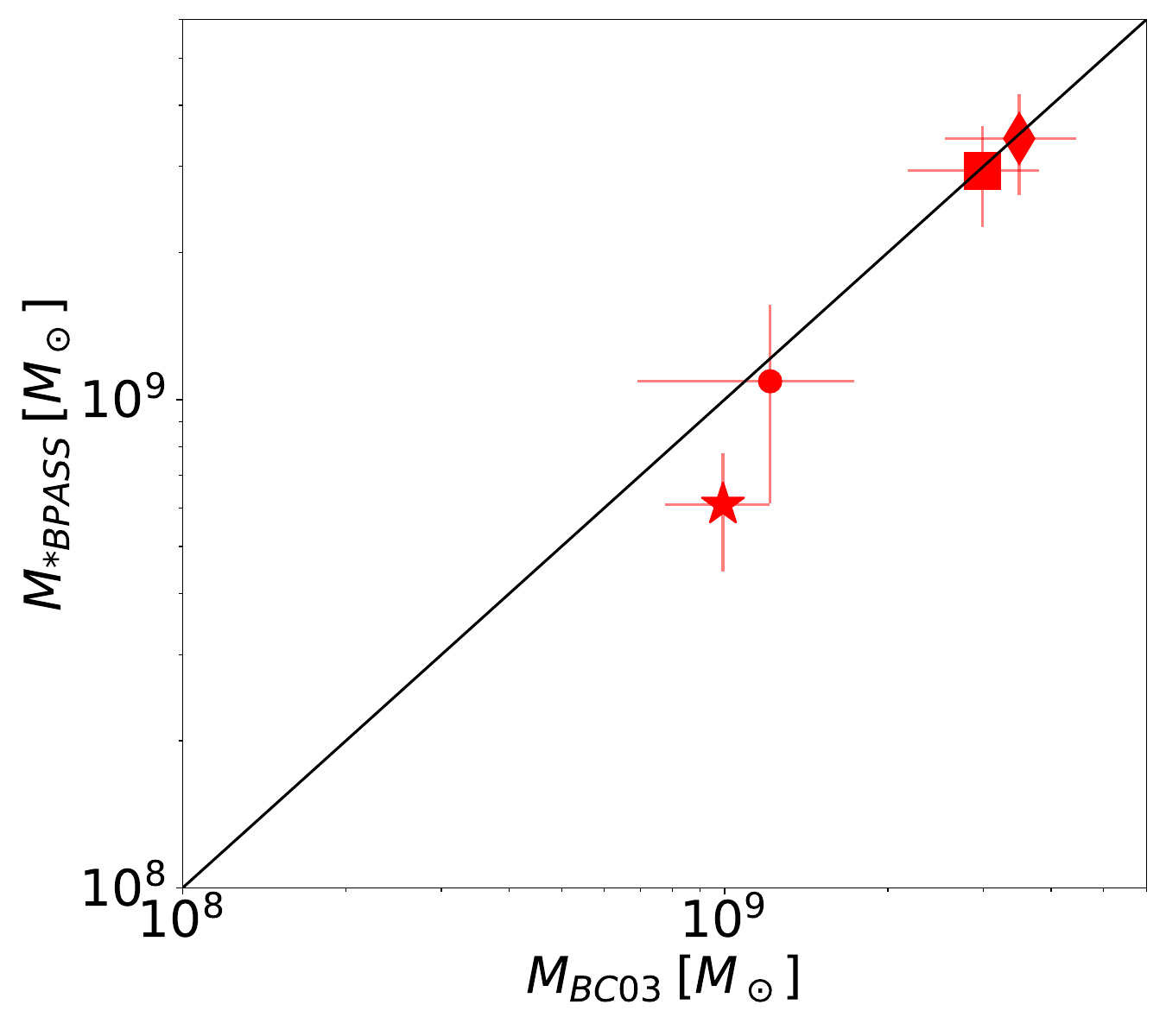}
\end{minipage}%
\caption{Comparisons of the optical attenuation, $A_{\mathrm{FUV}}/A_V$, SFR, and stellar mass computed using the JWST+ALMA dataset. The results on the x-axis were obtained with BC03 and those on the y-axis with BPASS. In this comparison, \(A_{\mathrm{FUV}}/A_V\) was computed from the Bayesian mean attenuation values. The error bars represent the Bayesian standard deviations, except for \(A_{\mathrm{FUV}}/A_V\), for which uncertainties are propagated assuming independent errors. Each galaxy is represented with a symbol: $\bullet$ for YD1, $\blacklozenge$ for YD4, $\blacksquare$ for YD7, and $\star$ for Y1. The black line represents the 1:1 relation.}
\label{fig:results_ssp}
\end{figure}

We allowed the attenuation in the ISM ($A_V^{\mathrm{ISM}}$), the ratio between the ISM and birth-cloud attenuation ($\mu$), and the slopes of the attenuation curves in the BCs ($n_{\mathrm{BC}}$) and ISM ($n_{\mathrm{ISM}}$) to vary. We considered $A_V^{\mathrm{ISM}}$ values between 0 and 1.5 mag and $\mu$ values between 0.4 and 0.9, with a step of 0.1. For both $n_{\mathrm{ISM}}$ and $n_{\mathrm{BC}}$, we used three discrete values, $-0.7$, $-1.0$, and $-1.3$. These values cover attenuation curves from relatively shallow to steep slopes and are motivated by previous observational studies \citep[e.g.][]{lofaro, buat19, pantoni, seille24} and simulations \citep[e.g.][]{chevallard, roebuck, trayford}.

Given the limited number of observational constraints available at these redshifts, we do not expect the attenuation slopes of the BC and ISM components to be constrained independently. We therefore used this grid to explore the effect of different attenuation-curve shapes on the inferred physical properties. However, the applicability of this age-dependent attenuation prescription to galaxies at z $\sim$ 8 remains uncertain, as the timescale over which young stars remain embedded in their birth clouds and the relative distribution of stars and dust may differ from those in nearby galaxies \citep{yung}. Consequently, the effective attenuation curves and the inferred physical properties may depend on this assumed age-dependent attenuation.

For the dust re-emission, we used the models of \cite{draine07}, updated by \cite{draine14}. These models describe the emission from diffuse dust heated by the stellar radiation field. We fixed the minimum radiation field to $U_{\mathrm{min}}=17.00$ \citep{burgarella}. Since only one ALMA continuum measurement is available for each galaxy, the infrared SED shape cannot be independently constrained. We therefore adopted a fixed value to reduce the number of free parameters. However, this assumption affects the conversion of the observed ALMA flux into an integrated infrared luminosity and may consequently influence the inferred dust attenuation and SFRs through the energy-balance constraint. The polycyclic aromatic hydrocarbon (PAH) abundance, $q_{\mathrm{PAH}}$, was fixed to 0.47, following the low PAH abundances expected for chemically young galaxies at these redshifts \citep{burgarella}.

We evaluated the quality of the SED fits using the reduced $\chi^2$ values provided by CIGALE, defined as $\chi^2 /(N_{obs} - 1)$, where $N_{obs}$ is the number of observational constraints included in the likelihood. This normalisation does not account for the effective number of free parameters in the model, which we estimated separately through Monte Carlo simulations. Depending on the dataset used, the fits include eleven or twelve observational constraints for YD1, YD4, and YD7, and thirteen or fourteen for Y1. The physical parameters and their uncertainties were generally obtained from the likelihood-weighted means and standard deviations of the posterior probability distributions. Throughout this work, the SFRs derived from our SED fits were averaged over the last 10 Myr.

For the analysis of attenuation-curve shapes presented in Sects. \ref{subsec:sfh} and \ref{sec:attenuation}, we computed $A_\lambda/A_V$ for each model with $A_V>0$ and derived the corresponding posterior distributions by weighting each ratio by the model likelihood. This approach accounts for the covariance between $A_\lambda$ and $A_V$. Consistent with the Bayesian estimates of the other physical parameters, we report the likelihood-weighted means and standard deviations of these distributions.

Given the limited number of observational constraints and the complexity of the model grids, the effective number of degrees of freedom cannot be reliably estimated by simply subtracting the number of model parameters from the number of observations. We therefore estimated it empirically using Monte Carlo simulations (inspired by the method used in \cite{smith12}). For each galaxy and SFH prescription, we generated 1,000 simulated datasets by perturbing the observables predicted by the best-fitting model with Gaussian noise. The noise levels accounted for the observational uncertainties and an additional 10\% relative uncertainty in the observed measurements. Each simulated dataset was then fitted using the corresponding model grid, with the adopted uncertainties included in the simulated catalogue to avoid double-counting the additional error term. We fitted the resulting distribution of minimum $\chi^{2}$ values with a theoretical $\chi^{2}$ distribution to estimate the effective number of degrees of freedom. We also estimated empirical goodness-of-fit p-values from the fraction of simulated minimum $\chi^{2}$ values greater than or equal to the observed minimum $\chi^{2}$, applying a finite-sample correction.

For each galaxy, we performed SED fits using two datasets (with and without ALMA constraints) and the two SFH prescriptions described above. For simplicity, we refer to these datasets as JWST+ALMA and JWST-only, respectively, although both include the HST photometry and JWST spectroscopic constraints. We also tested both BC03 and BPASS. This allows us to investigate separately the effects of the FIR constraints, the assumed SFH, and the stellar population model on the inferred physical properties.

\section{Impact of the choice of data and models on the fits\label{sec:impact-data}}

\subsection{Impact of stellar population models}\label{subsec:ssp}

We first investigate the impact of the adopted SPS model on the inferred physical properties. To isolate this effect, we fixed the SFH to the delayed prescription and compared the results obtained with the BC03 and BPASS models using the JWST+ALMA dataset (Fig.~\ref{fig:results_ssp}).

The choice of stellar population model produces only modest differences across the sample. BPASS generally gives slightly lower stellar masses than BC03, by up to $\sim0.2$ dex. The largest difference is found for Y1, while the other galaxies show smaller shifts. Since the comparison was performed using the same delayed SFH for all galaxies, this difference cannot be attributed to the assumed SFH. It likely reflects the different stellar populations required by the BC03 and BPASS models to reproduce the UV and nebular emission of Y1. This behaviour is consistent with the effect expected from binary stellar evolution. Binary interactions produce a harder and more extended UV radiation field than single-star models, allowing the observed UV and nebular emission to be reproduced with a slightly lower stellar mass \citep{stanway, seille24}.

The differences in $A_V$, $A_{\mathrm{FUV}}/A_V$, and SFR remain small compared with the corresponding uncertainties. Here, $A_{\mathrm{FUV}}/A_V$ is used as a proxy for the slope of the attenuation curve, with higher values corresponding to steeper curves. We investigate the attenuation-curve properties in more detail in Sect.~\ref{sec:attenuation}. Therefore, the choice of SPS model mainly affects the inferred stellar mass, while the other physical parameters remain broadly consistent.

We also compared the quality of the BC03 and BPASS fits using the Bayesian information criterion \citep[BIC; adapted from][]{salmon}. Since both models use the same number of free parameters, the difference in BIC is equivalent to the difference between the corresponding best-fitting $\chi^2$ values. The values obtained for our sample are $|\Delta\mathrm{BIC}|=0.03-0.35$, well below the values usually associated with positive or strong evidence for one model over the other.

The current data therefore do not provide a statistical preference for either SPS model. We adopted BPASS as our reference model for the remainder of the paper because binary evolution is expected to be relevant for low-metallicity, high-redshift galaxies \citep{eldridge_22}. The BC03 comparison was used to estimate the systematic uncertainty associated with this choice.

\begin{figure}
\begin{minipage}{.5\linewidth}
  \centering
  \includegraphics[width=0.9\textwidth]{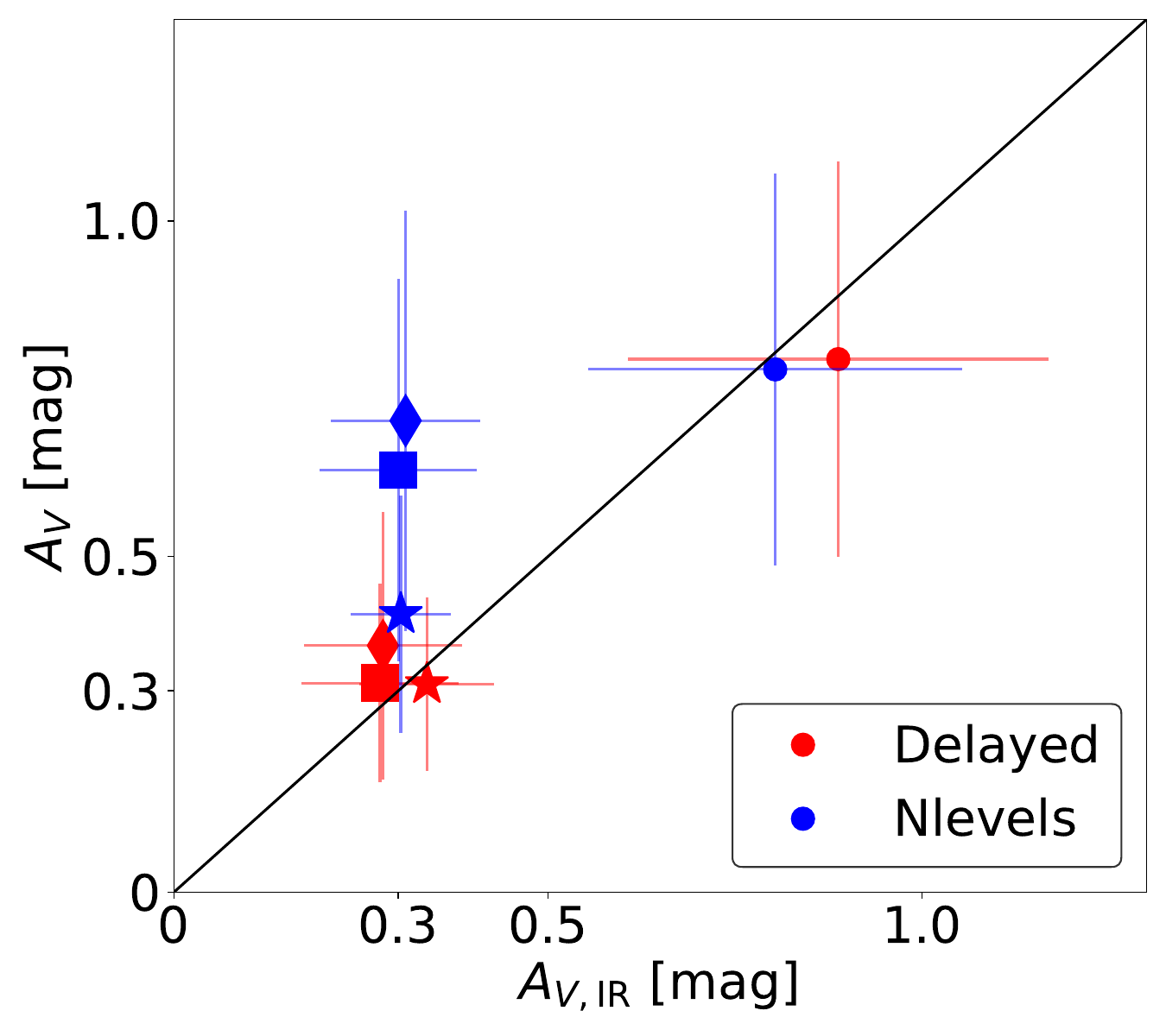}
\end{minipage}%
\begin{minipage}{.5\linewidth}
  \centering
  \includegraphics[width=0.9\textwidth]{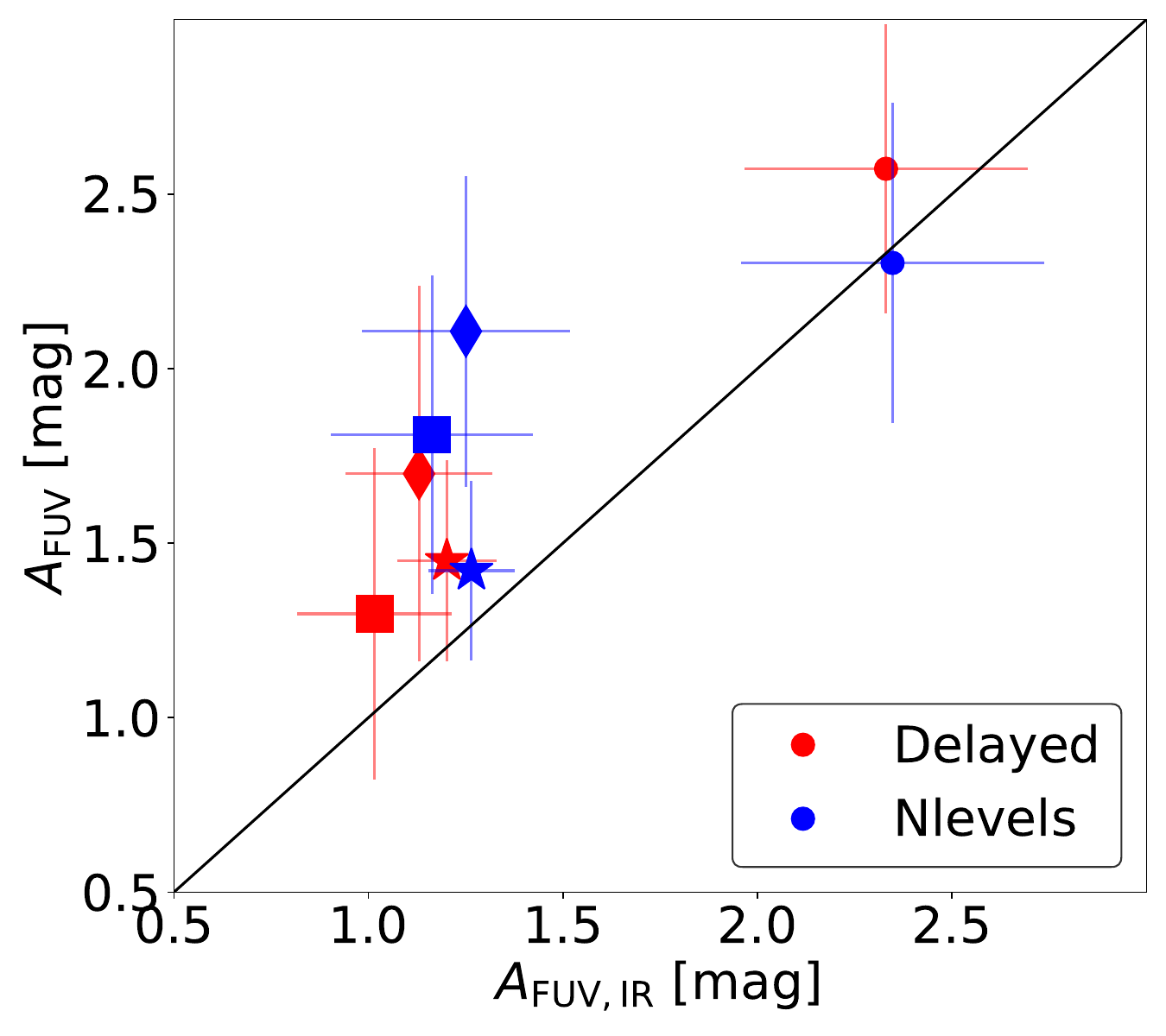}
\end{minipage}
\begin{minipage}{.49\linewidth}
  \centering
  \includegraphics[width=0.9\textwidth]{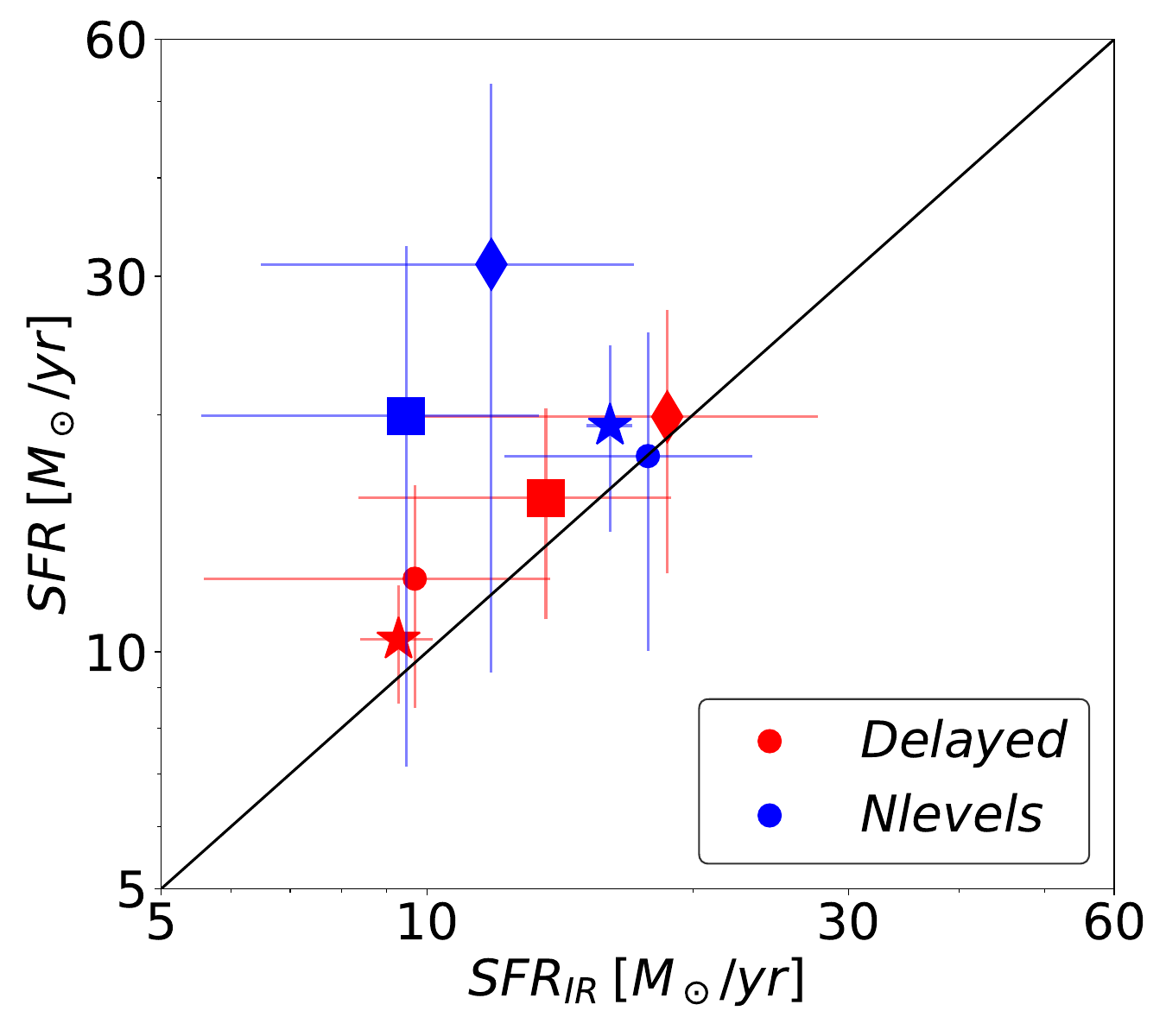}
\end{minipage}
\begin{minipage}{.49\linewidth}
  \centering
  \includegraphics[width=0.9\textwidth]{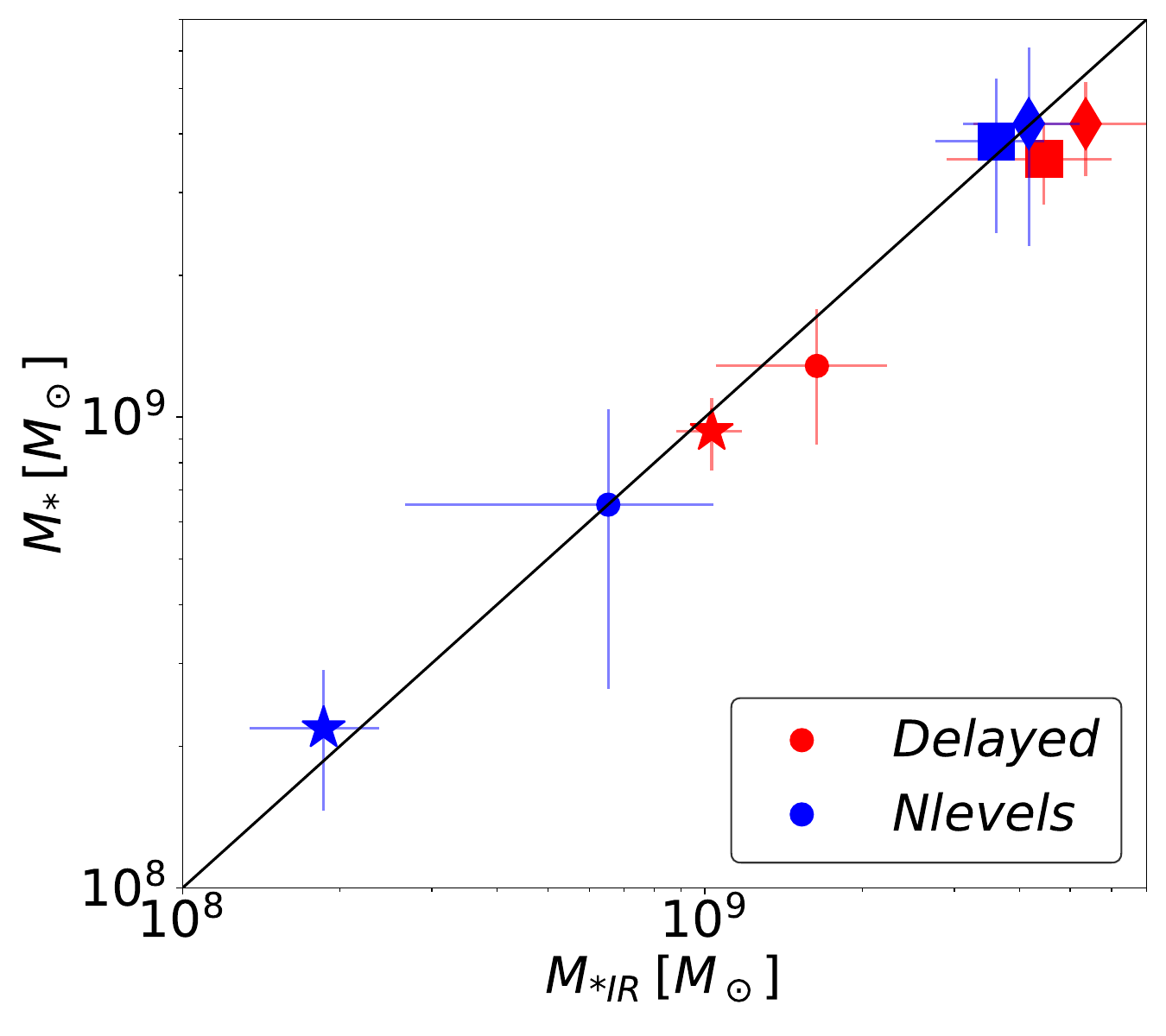}
\end{minipage}%
\caption{Comparison of the inferred physical parameters ($A_V$, $A_{\mathrm{FUV}}$, SFR, and stellar mass) for the four galaxies in our sample under different modelling assumptions: JWST+ALMA on the x-axis and JWST-only on the y-axis. Error bars represent the Bayesian standard deviations. Each galaxy is represented with a symbol: $\bullet$ for YD1, $\blacklozenge$ for YD4, $\blacksquare$ for YD7, and $\star$ for Y1. Red and blue symbols correspond to delayed and non-parametric SFHs, respectively.}
\label{fig:results_sfh}
\end{figure}

\begin{figure}
\begin{minipage}{.5\linewidth}
  \centering
  \includegraphics[width=0.9\textwidth]{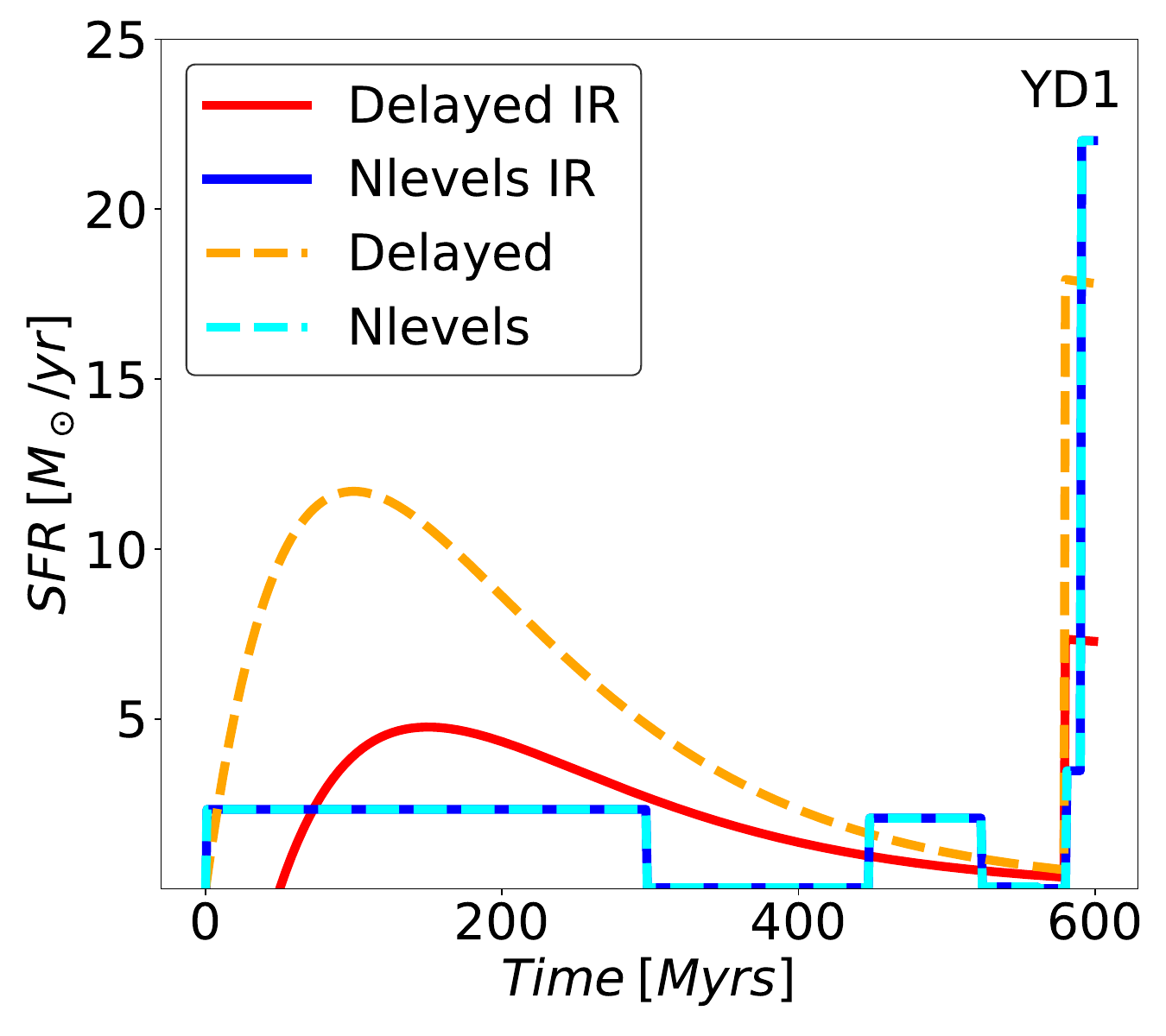}
\end{minipage}%
\begin{minipage}{.5\linewidth}
  \centering
  \includegraphics[width=0.9\textwidth]{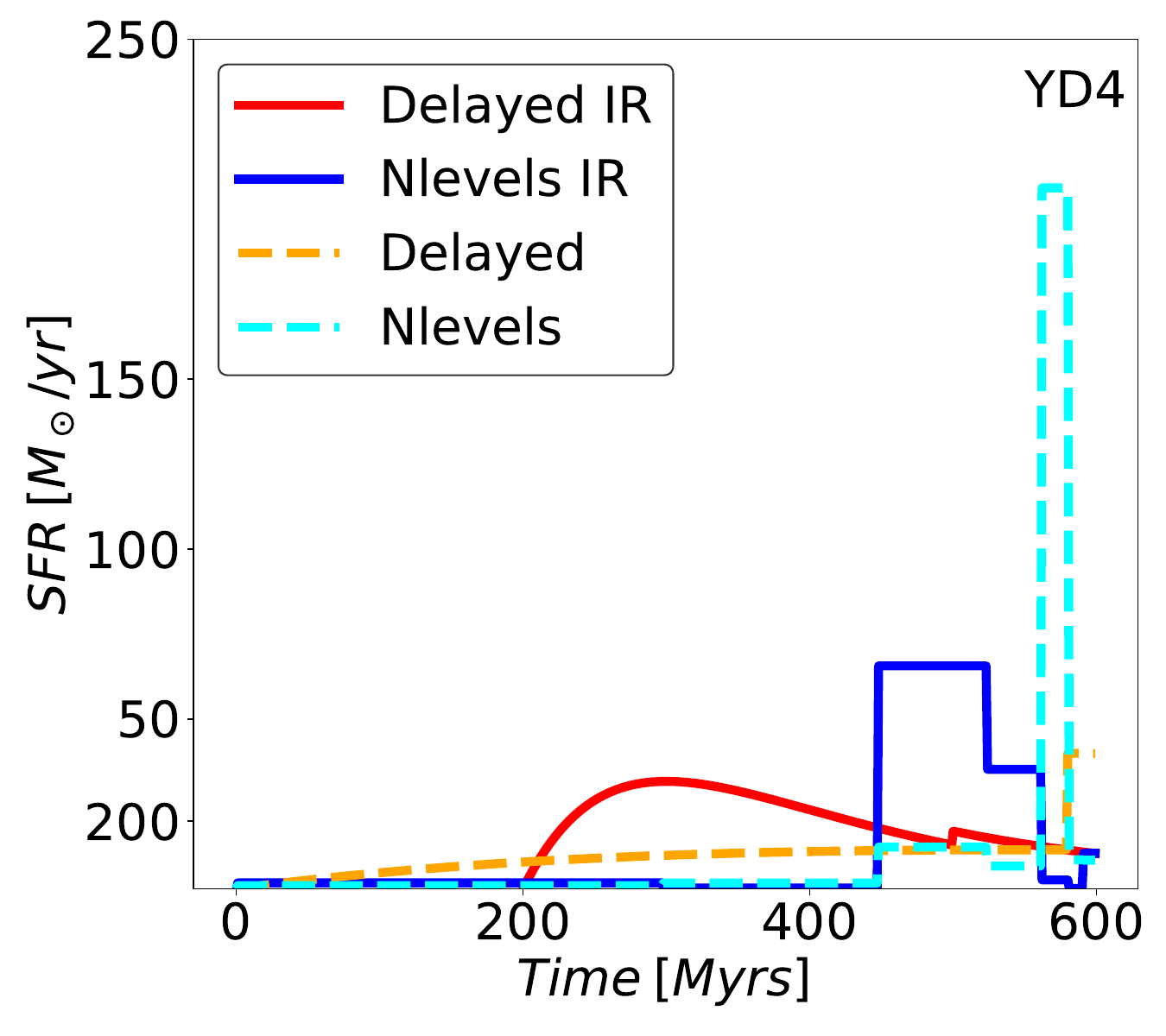}
\end{minipage}
\begin{minipage}{.49\linewidth}
  \centering
  \includegraphics[width=0.9\textwidth]{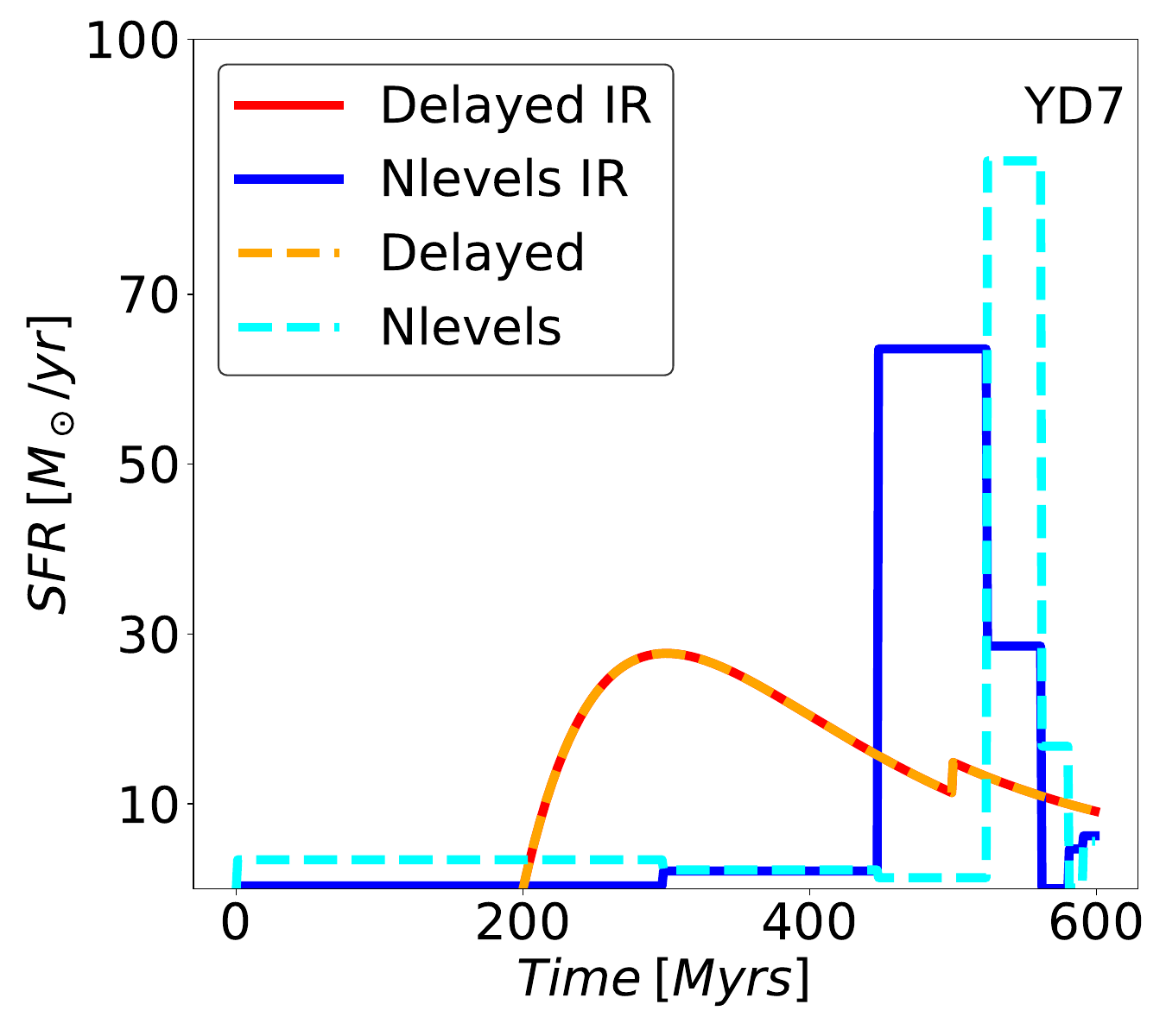}
\end{minipage}
\begin{minipage}{.49\linewidth}
  \centering
  \includegraphics[width=0.9\textwidth]{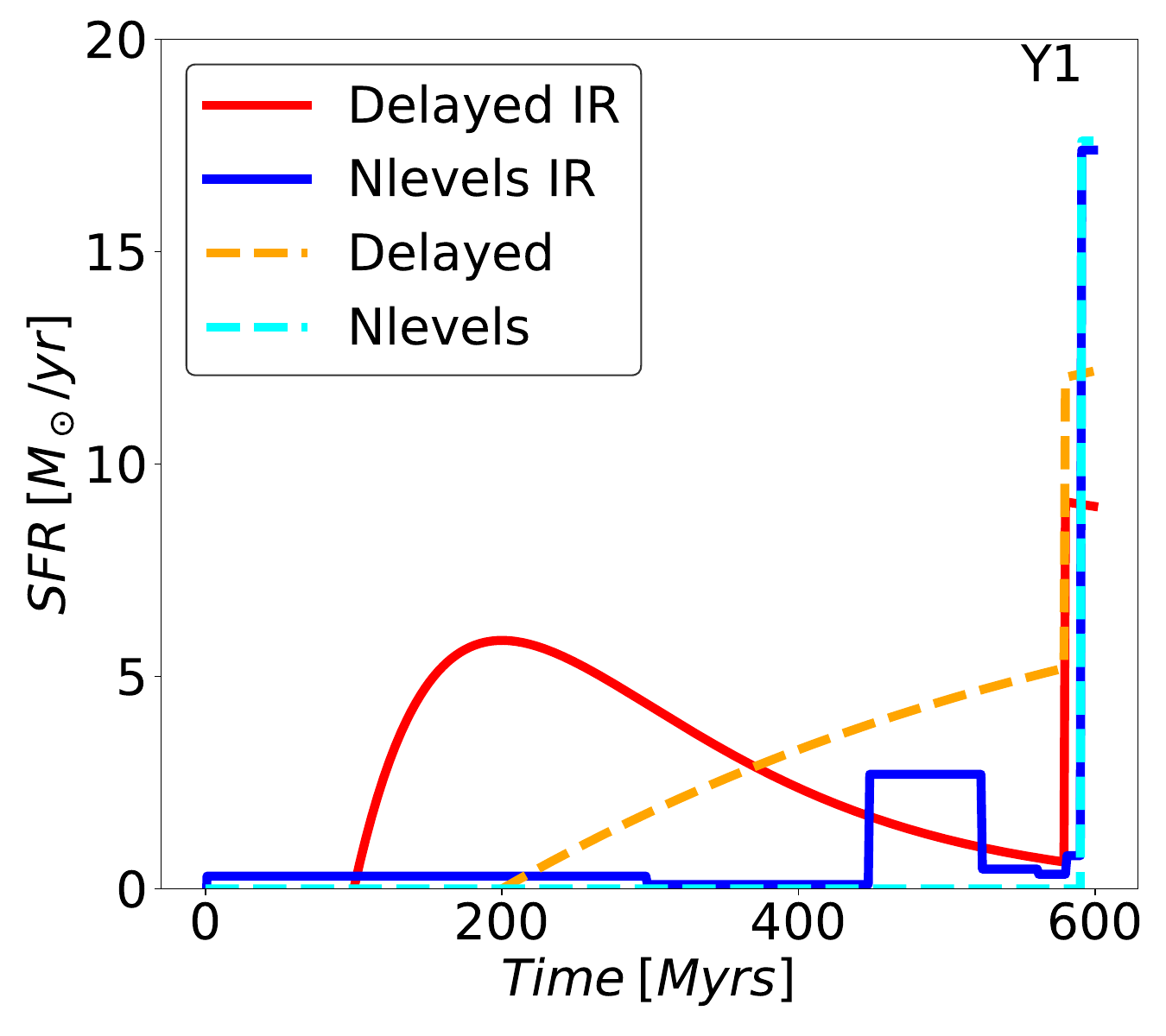}
\end{minipage}%
\caption{Reconstructed SFHs for the four galaxies obtained with the delayed and Nlevels prescriptions. The solid lines show the SFHs of the best-fitting models obtained when combining JWST and ALMA observations, while the dashed lines show the corresponding results obtained from the JWST-only dataset. These curves represent individual best-fitting solutions rather than Bayesian estimates of the SFHs; their differences should therefore not be interpreted as statistically significant at any given time.}
\label{fig:sfh_indi}
\end{figure}

\begin{figure}
\begin{minipage}{.5\linewidth}
  \centering
  \includegraphics[width=0.9\textwidth]{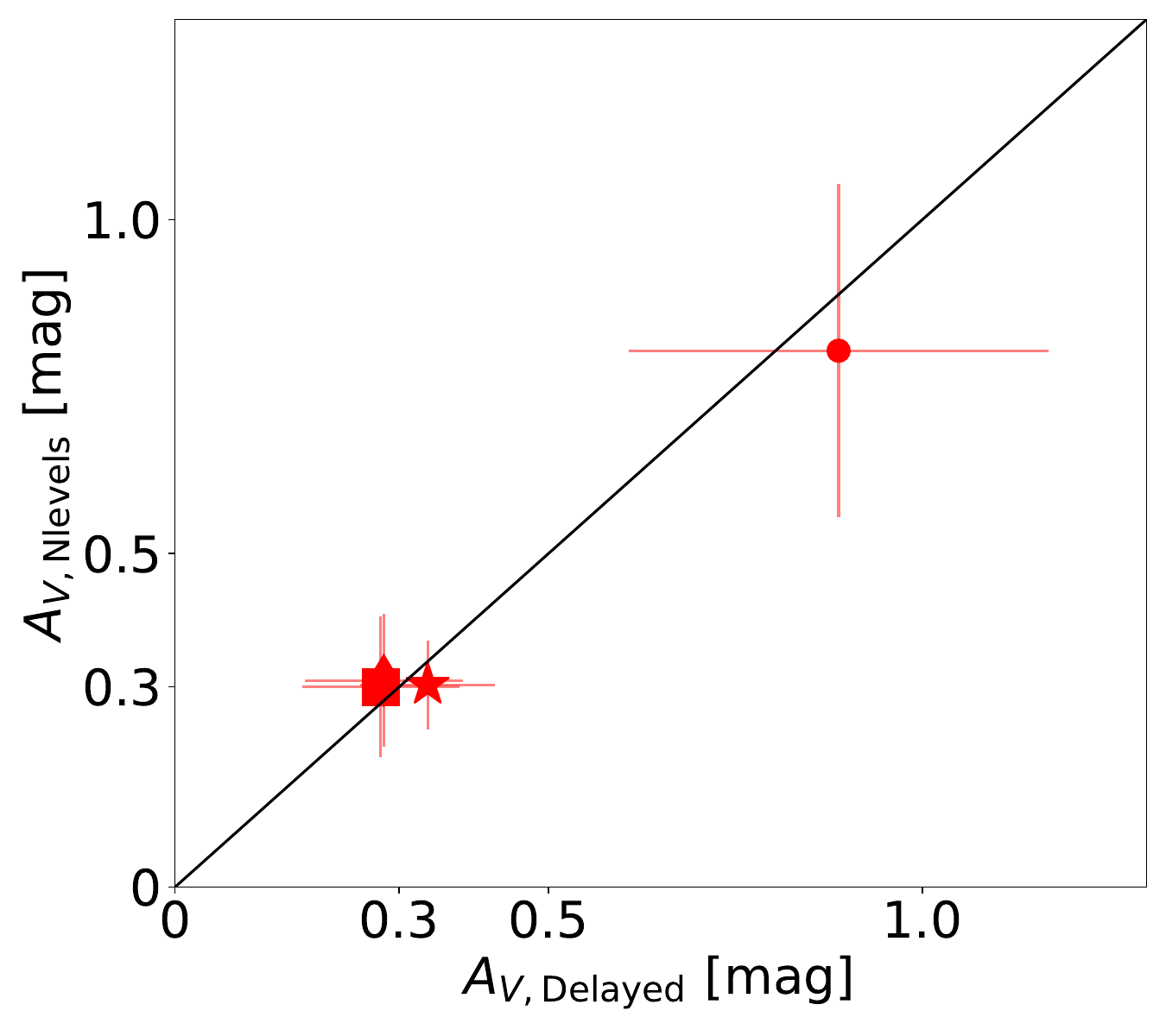}
\end{minipage}%
\begin{minipage}{.5\linewidth}
  \centering
  \includegraphics[width=0.9\textwidth]{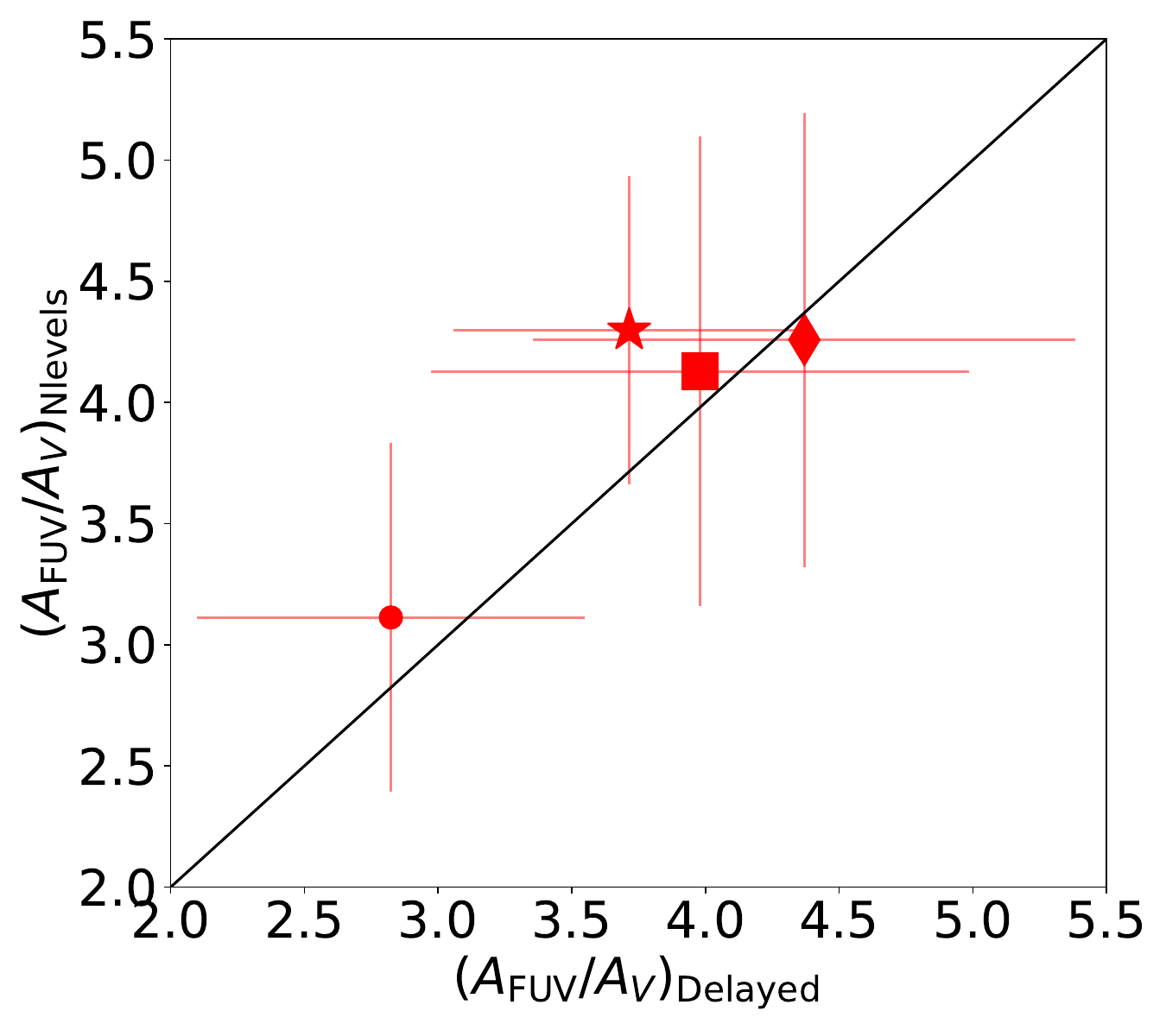}
\end{minipage}
\begin{minipage}{.49\linewidth}
  \centering
  \includegraphics[width=0.9\textwidth]{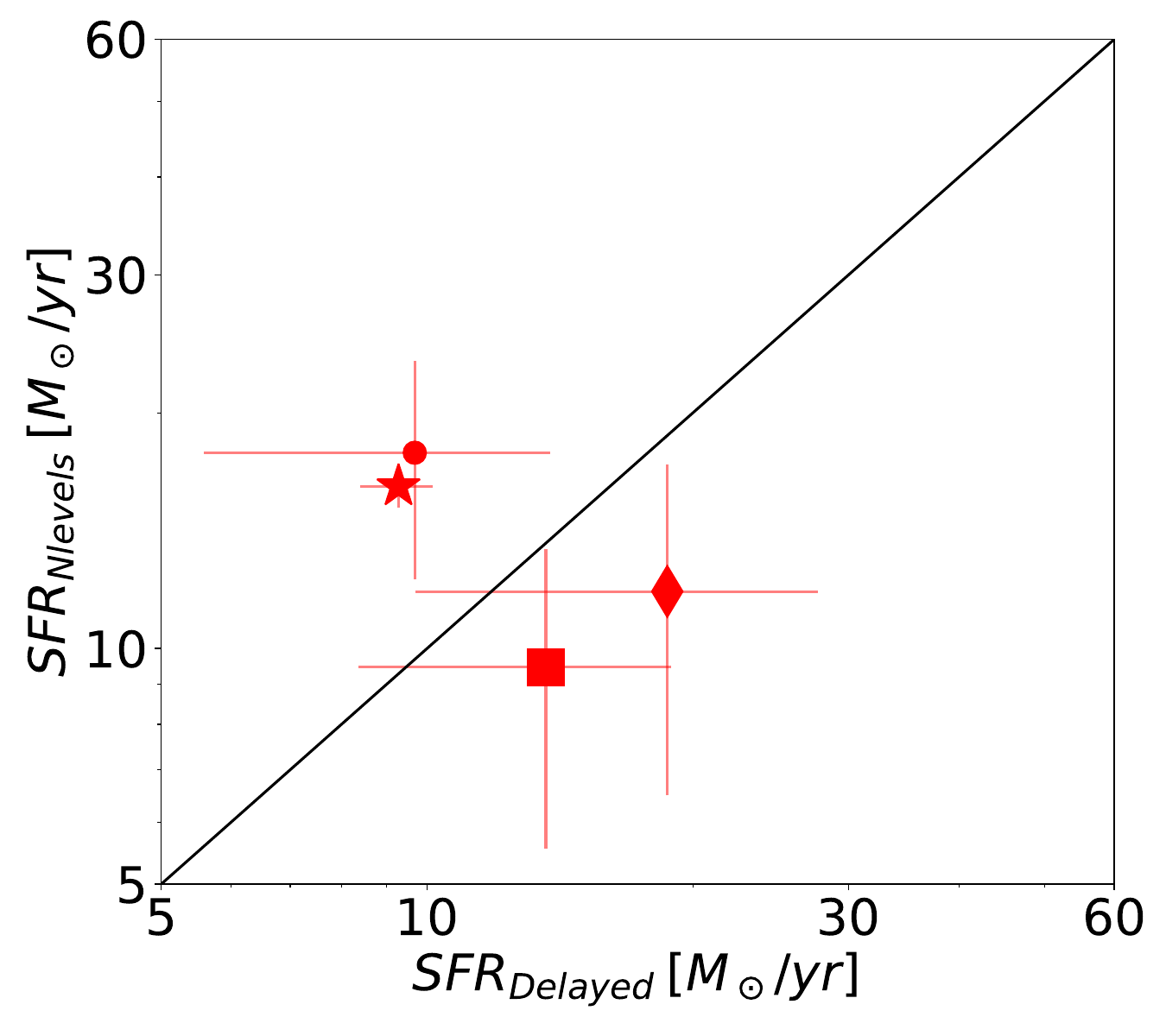}
\end{minipage}
\begin{minipage}{.49\linewidth}
  \centering
  \includegraphics[width=0.9\textwidth]{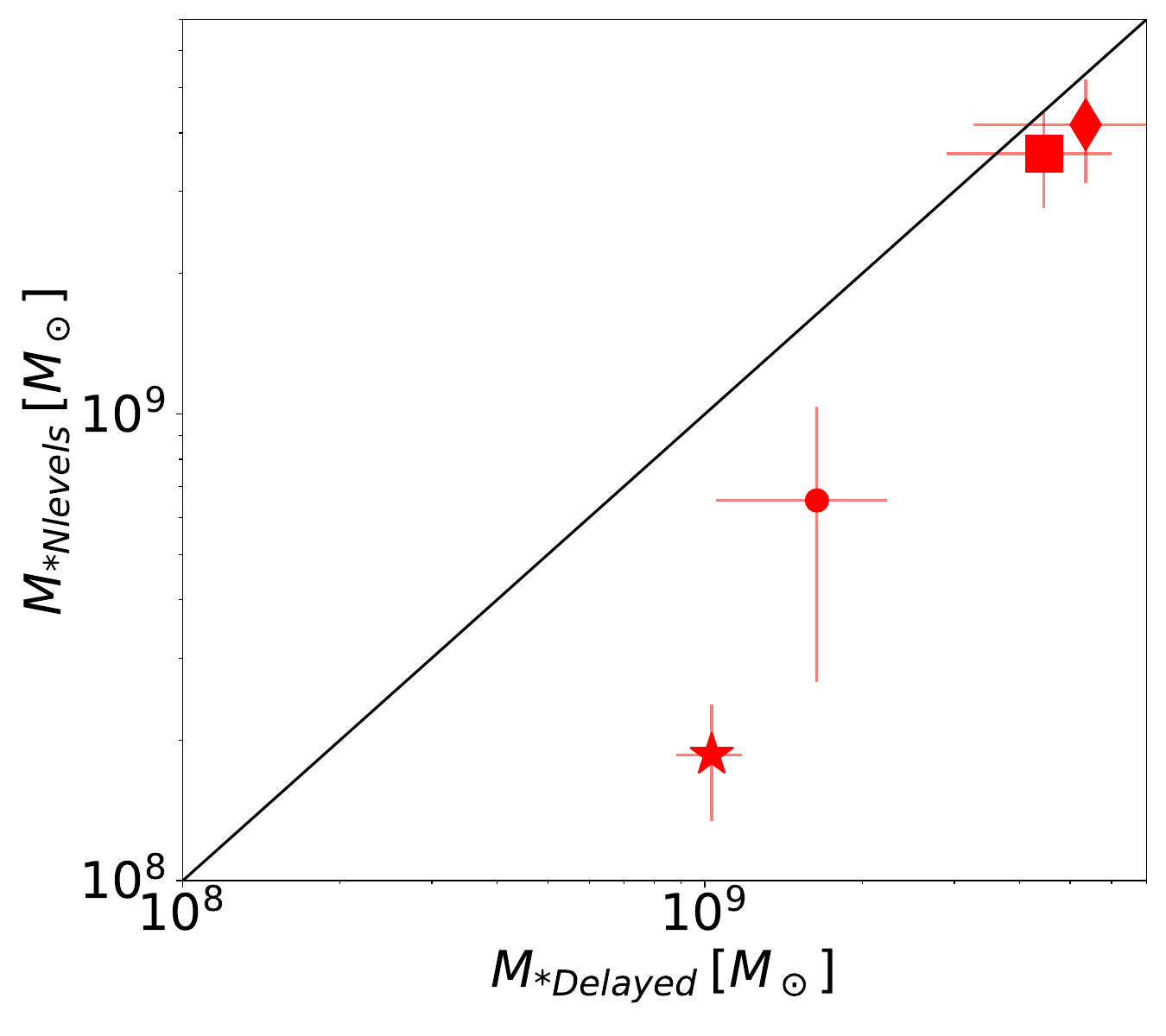}
\end{minipage}%
\caption{Comparison of the inferred physical parameters ($A_V$, $A_{\mathrm{FUV}}/A_V$, SFR, and stellar mass) for the four galaxies in our sample under different SFH modelling assumptions: delayed on the x-axis and Nlevels on the y-axis. Error bars represent the Bayesian standard deviations. Each galaxy is represented with a symbol: $\bullet$ for YD1, $\blacklozenge$ for YD4, $\blacksquare$ for YD7, and $\star$ for Y1.}
\label{fig:results_sfh_ir}
\end{figure}

\subsection{Impact of FIR constraints}\label{subsec:fir_constraints}

We first investigate how the inclusion of FIR constraints affects the inferred physical properties of our galaxies. Fig.~\ref{fig:results_sfh} compares the results obtained from JWST-only and JWST+ALMA datasets for both the delayed and Nlevels SFHs, while the corresponding reconstructed SFHs are shown in Fig.~\ref{fig:sfh_indi}. The SFHs shown in Fig.~\ref{fig:sfh_indi} correspond to the best-fitting models and are intended to illustrate the range of temporal behaviours obtained under different modelling assumptions. We focus here on the effect of adding the FIR constraints for each SFH prescription separately; the differences between the delayed and Nlevels SFHs are discussed in Sect.~\ref{subsec:sfh}.

 The inclusion of ALMA has a limited impact on the inferred stellar masses, which remain broadly consistent within the uncertainties. Its main effect is instead on the recent star-formation activity and dust attenuation. For Y1 and YD1, $A_{\mathrm{FUV}}$ remains relatively stable when the FIR constraints are included. In contrast, YD4 and YD7 show a decrease in $A_{\mathrm{FUV}}$, particularly for the Nlevels SFH. For the delayed SFH, $A_{\mathrm{FUV}}$ decreases from 1.70 to 1.13 mag for YD4 and from 1.30 to 1.02 mag for YD7. The corresponding changes are larger for the Nlevels SFH, with $A_{\mathrm{FUV}}$ decreasing from 2.11 to 1.25 mag for YD4 and from 1.81 to 1.16 mag for YD7. For YD1, $A_{\mathrm{FUV}}$ changes from 2.57 to 2.33 mag for the delayed SFH, while it remains almost unchanged for Nlevels, changing from 2.30 to 2.35 mag. For Y1, the corresponding values change from 1.45 to 1.20 mag for the delayed SFH and from 1.42 to 1.26 mag for Nlevels. Similar trends are found for $A_V$ in YD4 and YD7, with a decrease of more than 50\% for the Nlevels SFH.

Although the inclusion of ALMA shifts the mean attenuation values towards lower attenuation for YD4 and YD7, these differences remain comparable to the associated uncertainties. The Bayesian standard deviations of both $A_V$ and $A_{\mathrm{FUV}}$ are smaller in the JWST+ALMA fits for all four galaxies and both SFH prescriptions. For instance, for the Nlevels SFH, the uncertainties on $A_{\mathrm{FUV}}$ decrease from 0.45 to 0.27 mag for YD4 and from 0.46 to 0.26 mag for YD7. Thus, the FIR constraints help restrict the range of allowed attenuation solutions, even when the shifts in the inferred attenuation values are comparable to their uncertainties.

The changes in attenuation are accompanied by changes in the inferred recent star-formation activity. For Y1 and YD1, the SFRs derived from the JWST-only and JWST+ALMA fits remain broadly consistent within the uncertainties for both SFHs. In contrast, the SFR decreases for YD4 and YD7 when the ALMA data are included, with the largest differences obtained for the Nlevels SFH. This behaviour is also visible in Fig.~\ref{fig:sfh_indi}, where the Nlevels solutions show a larger displacement between the JWST-only and JWST+ALMA fits than the delayed solutions. The larger variation of the Nlevels results is consistent with the greater flexibility of this SFH to produce different recent star-formation episodes.

The changes in $A_{\mathrm{FUV}}$ and SFR are therefore linked through the SED fitting. In the JWST-only fits, solutions with higher recent SFRs can be associated with larger FUV attenuation, since a larger intrinsic UV luminosity is required to reproduce the observed UV emission. When the ALMA constraint is added, the FIR emission provides an additional constraint on the energy absorbed by dust. For YD4 and YD7, this shifts the preferred solutions towards lower $A_{\mathrm{FUV}}$ and lower recent SFRs. This behaviour is particularly clear for the Nlevels SFH, for which the JWST-only data allow a broader range of recent star-formation histories. The decrease in $A_{\mathrm{FUV}}$ is therefore consistent with the lower inferred SFRs, although both quantities remain coupled to the assumed SFH and the FIR energy-balance constraint.

The larger variations found for YD4 and YD7 may be related to the limited constraints on their rest-frame UV continuum from JWST photometry alone. The shortest-wavelength photometric point is not perfectly reproduced by the models, particularly for these two galaxies. Since this point lies close to the Lyman break (see the SEDs in Fig.~\ref{fig:seds}), its discrepancy may partly reflect uncertainties related to intergalactic medium absorption rather than dust attenuation. Although this point does not directly constrain the attenuation curve at longer UV wavelengths, the limited UV information leaves degeneracies between the intrinsic stellar emission, recent star formation activity, and dust attenuation. These quantities are fitted simultaneously, and different combinations can reproduce the available photometry. The addition of ALMA helps reduce these degeneracies by providing an independent constraint on the dust-reprocessed emission. Overall, the FIR constraints have little impact on the inferred stellar masses but help reduce the degeneracy between recent star formation and dust attenuation, particularly for YD4 and YD7.

\subsection{Impact of the SFH parametrisation}\label{subsec:sfh}

We now investigate the dependence of the inferred physical properties on the adopted SFH, using the JWST+ALMA dataset. We compare the delayed and Nlevels prescriptions to estimate the systematic uncertainty associated with the assumed temporal evolution of star formation.

Non-parametric SFHs provide greater flexibility to describe complex and bursty SFHs. They have also been shown to recover simulated SFHs with lower biases than parametric prescriptions, although their results can depend on the adopted priors \citep{leja, leja19}. Parametric SFHs, in contrast, impose stronger assumptions on the evolution of the SFR and can lead to systematic differences in the inferred stellar masses, SFRs, and ages \citep{carnall19}.

In our implementation, the delayed SFH requires approximately one-third less fitting time than the Nlevels prescription. It also uses a simpler parametrisation and facilitates comparison with previous studies using parametric SFHs.

Both prescriptions reproduce the JWST+ALMA observations, with CIGALE reduced \(\chi^2\) values ranging from 0.73 to 1.00 for the delayed SFH and from 0.61 to 1.20 for the Nlevels SFH. Our Monte Carlo simulations yield effective numbers of degrees of freedom ranging from 7.30 to 10.07 for the delayed SFH and from 6.93 to 9.21 for Nlevels. These values are lower than the number of observational constraints, with differences of less than one between the two prescriptions for each galaxy. The empirical p-values derived from the Monte Carlo distributions range from 0.105 to 0.144 for the delayed SFH and from 0.053 to 0.306 for the Nlevels SFH. Neither prescription is rejected at the 5\% significance level for any of the four galaxies, although the Nlevels fit for Y1 is close to this threshold.

To assess how strongly the model parameters are constrained by the observations, we compared their posterior distributions with those implied by the adopted grids. The degree of constraint varies substantially between parameters. For several galaxies, the posterior distributions of the ISM attenuation, \(A_V^{\mathrm{ISM}}\), are considerably narrower than the corresponding prior distributions, indicating that the observations restrict the range of allowed values within the adopted model grid. In contrast, some parameters describing the attenuation curve (\(\mu\), \(n_{\mathrm{ISM}}\), and \(n_{\mathrm{BC}}\)) and the delayed SFH retain broad posterior distributions, suggesting that they remain sensitive to the adopted parameter ranges and modelling assumptions. For Nlevels, the predefined library of SFH shapes does not allow an equivalent parameter-by-parameter comparison of the SFH priors and posteriors, although posterior distributions of the derived physical properties are obtained for both prescriptions.

Together, these analyses indicate that both SFH prescriptions provide fits consistent with the adopted noise assumptions and have comparable effective degrees of freedom, while not all individual model parameters are equally constrained. The minimum $\chi^2$ values are lower for Nlevels for YD1, YD4, and YD7, and for the delayed SFH for Y1. However, the goodness-of-fit analysis does not constitute a formal model-selection test. We therefore retain both prescriptions to assess the sensitivity of the inferred physical properties to the assumed SFH.

The stellar masses depend on the adopted SFH parametrisation, although the magnitude of the differences varies across the sample. The largest discrepancy is found for Y1, for which the Nlevels model yields a stellar mass approximately 0.74 dex lower than the delayed model, exceeding the reported marginal uncertainties. For YD1, the difference reaches approximately 0.40 dex, but is less pronounced relative to the uncertainties. Similar differences in stellar-mass estimates have been found in studies based on mock photometry \citep{leja, carnall19}. However, the stellar masses of YD4 and YD7 remain consistent between the two prescriptions. These differences illustrate how the adopted SFH can affect the inferred contribution of young and old stellar populations and, consequently, the stellar mass.

The inferred recent SFRs also depend on the adopted SFH. As shown in Fig.~\ref{fig:results_sfh_ir}, Nlevels yields higher values than the delayed model for Y1 and YD1, while the opposite trend is found for YD4 and YD7. The difference is particularly pronounced for Y1, where the inferred SFR increases from $(9 \pm 1)$ to $(16 \pm 1) M_{\odot}{yr}^{-1}$. For the other three galaxies, the differences are comparable to the reported uncertainties. Thus, although the reconstructed SFHs can exhibit substantially different temporal behaviours, their inferred recent SFRs are not always distinguishable within the uncertainties.

The attenuation properties are less sensitive to the adopted SFH. The inferred $A_V$ and $A_{\mathrm{FUV}}$ values differ by less than 11\% and 15\%, respectively, between the two prescriptions and remain consistent within the reported uncertainties for all four galaxies. Similarly, the $A_{\mathrm{FUV}}/A_V$ ratios obtained with the two SFH prescriptions are consistent within their Bayesian uncertainties. The largest relative differences in the mean ratios are found for YD1 and Y1 (10\% and 16\%, respectively), while those for YD4 and YD7 remain below 5\%. These results suggest that the inferred UV-to-optical attenuation slopes are relatively robust to the choice of SFH within our modelling framework. We investigate the attenuation curves in more detail in Sect. \ref{sec:attenuation}.

Overall, the assumed SFH affects the inferred stellar masses and recent SFRs, with differences that vary across the sample, while dust attenuation remains comparatively stable. Consistent with previous studies \citep{leja, leja19, carnall19}, these results highlight the sensitivity of SED-derived physical properties to the SFH parametrisation, even when both prescriptions provide satisfactory fits to the observations.

\begin{table*}
\caption{Physical properties of the galaxies in our sample.}
\centering
\begin{tabular}{|c|c|c|c|c|}
\hline
  \multicolumn{1}{|c|}{} &
  \multicolumn{1}{c|}{YD1} &
  \multicolumn{1}{c|}{YD4} &
  \multicolumn{1}{c|}{YD7} & 
  \multicolumn{1}{c|}{Y1} \\
  \hline
  Fit with delayed SFH & & & &\\
  \hline
$A_V$ & $0.89 \pm 0.28$ & $0.28 \pm 0.11$ & $0.28 \pm 0.10$ & $0.34 \pm 0.09$ \\
$A_{\mathrm{FUV}}/A_V$ & $2.82\pm 0.73$ & $4.37 \pm 1.01$ & $3.98 \pm 1.00$ & $3.71 \pm 0.66$ \\
SFR  & 10 $\pm$ 4 & 19 $\pm$ 9 &  14 $\pm$ 5 & 9 $\pm$ 1 \\
log $M_*$ & 9.2 $\pm$ 0.1 & 9.7 $\pm$ 0.1 &  9.6 $\pm$ 0.1 & 9.0 $\pm$ 0.2 \\
\hline
Fit with non-parametric SFH & & & & \\
  \hline
$A_V$ & $0.80 \pm 0.25$ & $0.31 \pm 0.10$ & $0.30 \pm 0.11$ & $0.30 \pm 0.07$ \\
$A_{\mathrm{FUV}}/A_V$ & $3.11 \pm 0.72$ & $4.26 \pm 0.94$ & $4.13 \pm 0.97$ & $4.30 \pm 0.64$ \\
SFR & 18 $\pm$ 6 & 12 $\pm$ 5 &  9 $\pm$ 4 & 16 $\pm$ 1 \\
log $M_*$ & 8.8 $\pm$ 0.1 & 9.6 $\pm$ 0.1 &  9.6 $\pm$ 0.1 & 8.3 $\pm$ 0.2 \\
\hline
Fit from the literature & & & & \\
  \hline
$A_V$ & 0.84 $\pm$ 0.22 & 0.65 $\pm$ 0.10 &  0.50 $\pm$ 0.12 & 0.92 $\pm$ 0.03\\
SFR & 15 $\pm$ 4 & 45 $\pm$ 9 &  31 $\pm$ 7 & 167 $\pm$ 19\\
log $M_*$ & 8.4 $\pm$ 0.1 & 9.2 $\pm$ 0.1 &  9.1 $\pm$ 0.1 & 8.9 $\pm$ 0.2\\
\hline
Fit from the literature & & & & \\
Harshan et al. (2024) & & & & \\
  \hline
$A_V$ & ... & ... &  ... & \(0.59\pm0.09\ /\ 0.58\pm0.06\)\\
SFR & ... & ... &  ... & \(69 \pm14\ /\ 83\pm12\)\\
log $M_*$ & ... & ... &  ... & \(8.88\pm0.08\ /\ 8.90\pm0.07\)\\
\hline
\end{tabular}
\tablefoot{Physical properties corrected for the lensing magnification derived from the JWST+ALMA SED fits using delayed and non-parametric SFHs, compared with literature estimates. Both $A_V$ and $A_{\mathrm{FUV}}/A_V$ are reported as Bayesian means and standard deviations. The literature values for YD1, YD4, and YD7 are from \cite{hashimoto}, who also included ALMA continuum observations, while the values for Y1 are from \cite{ma}, who did not include ALMA data. For \cite{harshan}, who included JWST+ALMA+HST data, only the Bagpipes results are reported. The values separated by slashes correspond to the double power-law and non-parametric SFH prescriptions, respectively. $A_V$ is expressed in magnitudes, SFRs in $M_\odot\,\mathrm{yr}^{-1}$, and stellar masses as $\log(M_\star/M_\odot)$.}
\label{table:results}
\end{table*}

\begin{figure}
\centering
    \includegraphics[width=\linewidth]{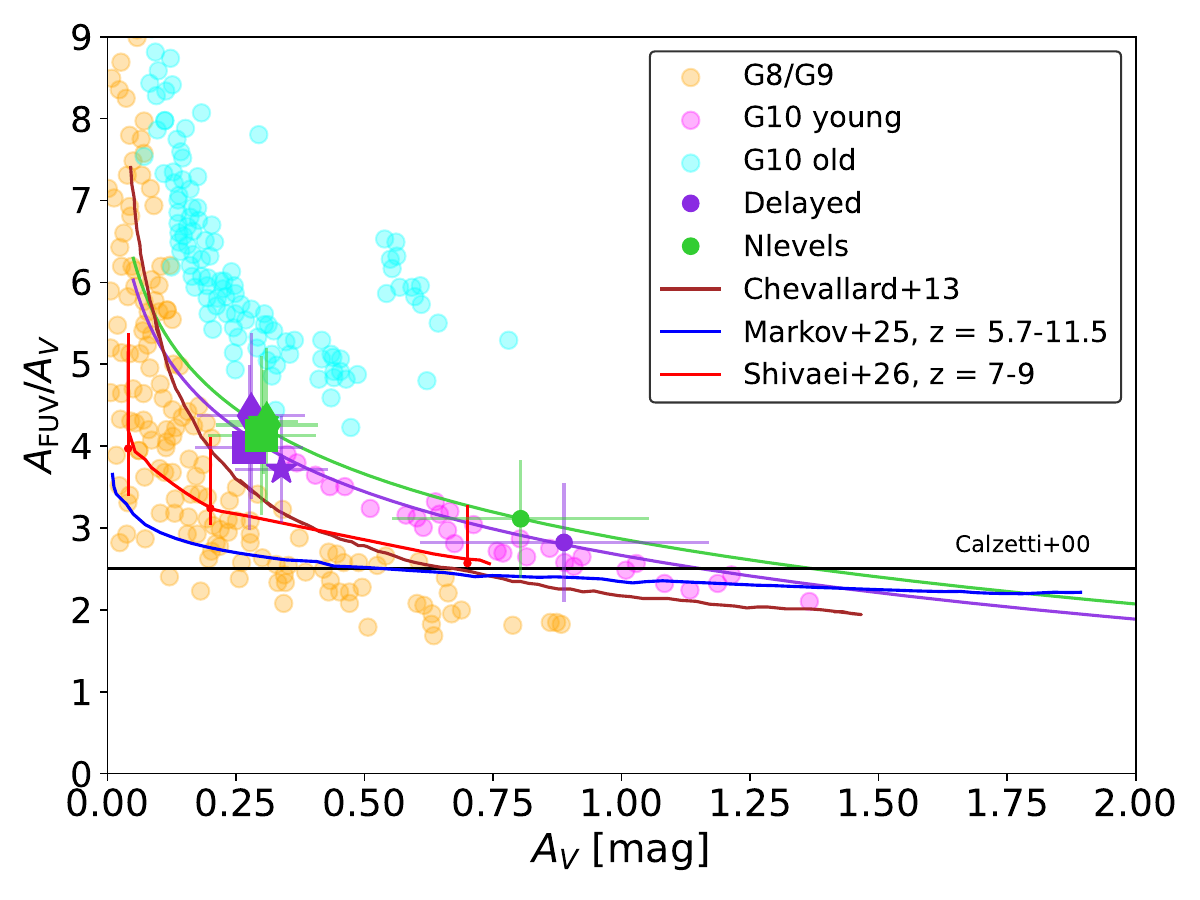}
      \caption{$A_{\mathrm{FUV}}/A_V$ as a function of the optical attenuation obtained with JWST+ALMA fits. Slopes obtained with a delayed (non-parametric) SFH are shown as purple (green) symbols. Each galaxy is represented with a symbol: $\bullet$ for YD1, $\blacklozenge$ for YD4, $\blacksquare$ for YD7, and $\star$ for Y1. Horizontal and vertical error bars represent the Bayesian standard deviations of $A_V$ and $A_{\mathrm{FUV}}/A_V$, respectively. A linear fit in \(\log_{10}(A_V)\) is shown for each SFH prescription to illustrate the trend. The measurements are compared to observational constraints from the literature \citep{markov25, shivaei25}, the relation of \cite{chevallard}, and simulations from \cite{dubois}.}
      \label{fig:aFUV}
\end{figure}

\section{Dust attenuation curves}\label{sec:attenuation}

\subsection{Relation between attenuation curve slope and dust attenuation}\label{subsec:attenuation}

We now investigate the shape of the dust attenuation curves inferred from the JWST+ALMA SED fits. We use the ratio $A_{\mathrm{FUV}}/A_V$ as a measure of the relative attenuation between the FUV and optical bands. Higher values correspond to steeper attenuation curves, while lower values indicate flatter, or greyer, curves. We consider the results obtained with both the delayed and non-parametric SFHs.

Fig.~\ref{fig:aFUV} shows the Bayesian mean of $A_{\mathrm{FUV}}/A_V$ as a function of the Bayesian estimate of $A_V$. The ratio and its uncertainties were computed following the procedure described in Sect.~\ref{sec:SED-fitting}. Since the curves are normalised by $A_V$, this representation removes the overall amplitude of the attenuation and focuses on its wavelength dependence. The effective shape of the curve can nevertheless vary with the relative contribution of stellar populations experiencing different attenuation. In the CF00 prescription, stars younger than 10 Myr are attenuated by both their birth clouds and the diffuse ISM, whereas older stars are affected only by the diffuse component. The relative contribution of these populations therefore depends on the assumed SFH and can modify the effective attenuation curve even after normalisation by $A_V$.

The galaxies show a tendency for $A_{\mathrm{FUV}}/A_V$ to decrease with increasing $A_V$, corresponding to flatter effective attenuation curves at higher attenuation. This trend is found for both SFH prescriptions, with Pearson correlation coefficients of $r=-0.94$ ($p=0.061$) for the delayed SFH and $r=-0.99$ ($p=0.010$) for Nlevels. However, given the small sample size and the presence of $A_V$ in the denominator of the ratio, these results should be interpreted cautiously and do not establish a general relation.

This behaviour is qualitatively consistent with previous observational studies showing that attenuation curves tend to become flatter with increasing $A_V$ \citep[e.g.][]{battisti20, boquien22, markov25, shivaei25}. More recently, \cite{maheson} investigates attenuation curves in galaxies at cosmic noon using JWST observations and finds a similar trend, with a large diversity of UV-to-optical slopes at low $A_V$ and progressively flatter curves at higher attenuation. Theoretical studies and radiative-transfer simulations have highlighted the role of dust optical depth, scattering, and the relative distribution of stars and dust in shaping effective attenuation curves \citep[e.g.][]{narayanan, dubois, matsumoto}. In particular, \cite{nakazako} investigate spatially resolved attenuation in simulated galaxies at $6 \leq z \leq 9$ and find that highly attenuated star-forming clumps exhibit flatter curves than less attenuated diffuse regions, even when adopting the same intrinsic dust properties. Our results are qualitatively consistent with this picture for both SFH prescriptions. Given our small sample and the assumptions of our attenuation model, we cannot determine which physical mechanisms are responsible for the inferred curve shapes.

The inferred attenuation slopes can also be compared with commonly used attenuation and extinction curves. The \cite{calzetti} attenuation curve has $A_{1500}/A_V \simeq 2.55$, while the Small Magellanic Cloud extinction curve has a substantially steeper UV rise, with $A_{1500}/A_V \simeq 4.7-4.8$ \citep{gordon, salim20}. This comparison remains qualitative, since effective attenuation curves also depend on the spatial distribution of stars and dust.

The position of the galaxies in Fig.~\ref{fig:aFUV} can also be compared with radiative-transfer simulations. YD4, YD7, and Y1 tend to occupy the region of steep curves and low attenuation, overlapping with the G10-Young simulations of \cite{dubois}. However, the uncertainties on the inferred slopes limit our ability to distinguish between the simulated populations. This comparison should therefore remain qualitative, particularly since our attenuation curves are inferred using a parametric attenuation prescription rather than directly from radiative-transfer modelling.

As discussed in Sect.~\ref{subsec:sfh}, the inferred attenuation slopes remain broadly consistent between the two SFH prescriptions within their uncertainties. The tendency towards flatter attenuation curves at higher $A_V$ is therefore recovered with both SFH prescriptions.

\subsection{Attenuation curves}

\begin{figure*}
\centering
  \includegraphics[width=\linewidth]{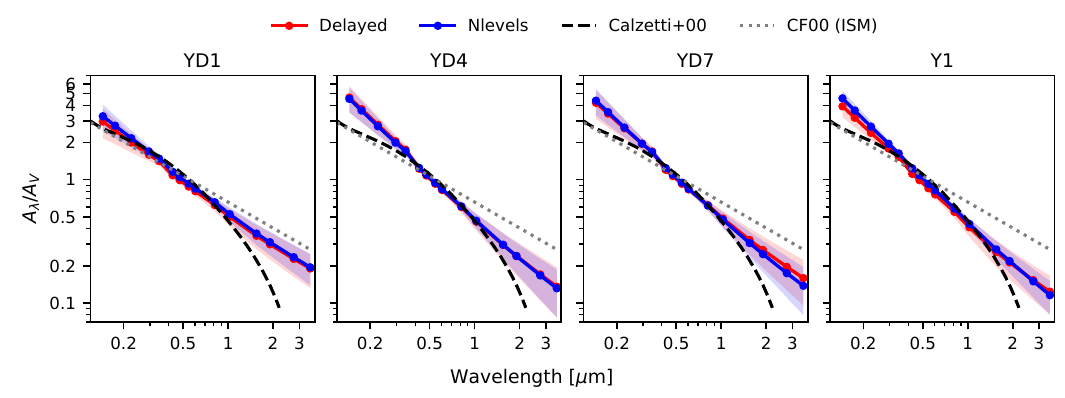}
\caption{Dust attenuation curves derived from the JWST+ALMA fits for the four galaxies using the delayed (red) and Nlevels (blue) SFH prescriptions. The solid coloured lines connect the Bayesian mean values of $A_\lambda/A_V$ obtained for 15 custom filters, while the shaded regions indicate one Bayesian standard deviation on either side of the mean at each wavelength. The ratios were computed for individual models before deriving their posterior distributions, thereby accounting for the covariance between $A_\lambda$ and $A_V$. The attenuation law of \cite{calzetti} and the diffuse ISM component of CF00 are shown for comparison.}
\label{fig:att_curves}
\end{figure*}

Fig.~\ref{fig:att_curves} shows the effective attenuation curves inferred from the JWST+ALMA fits. The curves were constructed from the attenuation computed in 15 rest-frame filters using the modified CF00 prescription. At each wavelength, we derived the Bayesian mean and standard deviation of $A_\lambda/A_V$ following the procedure described in Sect. \ref{sec:SED-fitting}. The resulting curves are therefore consistent with the Bayesian approach used to estimate the $A_{\mathrm{FUV}}/A_V$ ratios presented in Table \ref{table:results} and Fig. \ref{fig:aFUV}. Because the CF00 prescription applies different attenuation components to young and older stars, the shape of the effective attenuation curve depends on both the dust attenuation parameters and the relative contributions of these stellar populations.

In Fig. \ref{fig:att_curves}, YD1 exhibits the flattest attenuation curves in the UV, with slopes relatively close to that of the \cite{calzetti} attenuation law, whereas YD4, YD7, and Y1 show steeper and relatively similar UV slopes. For all four galaxies, the attenuation curves obtained with the two SFH prescriptions remain consistent within their Bayesian uncertainties, despite slightly steeper UV slopes obtained with Nlevels for YD1 and Y1.

At wavelengths longer than the V band, the mean attenuation curves lie below the diffuse ISM component of CF00 for all four galaxies. At approximately $1\,\mu$m, the normalised attenuation is 19–37\% lower than this reference curve, depending on the galaxy and SFH prescription. The relative deviations increase towards longer wavelengths and are generally smallest for YD1 and largest for Y1. However, no clear dependence of these deviations on the adopted SFH prescription is found within the Bayesian uncertainties. These deviations should also be interpreted in the context of our adopted attenuation grid, in which $-0.7$ (the standard value of the CF00 recipe) is the shallowest slope allowed for both attenuation components.

The differences in the inferred UV-to-optical slopes suggest that allowing the attenuation-curve shape to vary may be relevant even at these early cosmic epochs. However, the small sample size and the limited rest-frame UV constraints prevent us from drawing strong conclusions about the diversity or evolution of attenuation curves at these redshifts.

\section{Comparison with previous studies}\label{sec:comparison}

We compare our results with previous SED-fitting analyses of the same galaxies. The main studies considered here are \cite{hashimoto} for YD1, YD4, and YD7, and \cite{ma} for Y1. \cite{hashimoto} included ALMA continuum constraints for YD1, YD4, and YD7, as we did in this work, whereas \cite{ma} did not include the ALMA constraint for Y1. The comparison therefore allows us to assess how differences in the inferred physical properties arise when similar or different datasets are combined with different SED-modelling assumptions.

For YD1, YD4, and YD7, \cite{hashimoto} report stellar masses of $\log(M_\star/M_\odot)=8.4-9.2$ and SFRs of $15-45 M_\odot \mathrm{yr}^{-1}$ using JWST and ALMA observations. Our corresponding stellar masses are $\log(M_\star/M_\odot)=9.2$, $9.7$, and $9.6$, while our SFRs are $10$, $19$, and $14 M_\odot \mathrm{yr}^{-1}$ for YD1, YD4, and YD7, respectively (Table \ref{table:results}). The SFRs are lower than those of \cite{hashimoto} by about $0.2-0.4$ dex. The differences are within $1\sigma$ for YD1 but reach about $2\sigma$ for YD4 and YD7. The difference in stellar mass is larger, with our values higher by about $0.5-0.8$ dex, corresponding to differences of approximately $3.5-5.7\sigma$ given the quoted uncertainties.

The attenuation also differs between the two analyses. For YD1, our $A_V=0.89\pm0.28$ is consistent with the value of $0.84\pm0.22$ reported by \cite{hashimoto}. For YD4, our value of $0.28\pm0.11$ is lower than their $0.65\pm0.10$ by approximately $2.5\sigma$, while for YD7 our value of $0.28\pm0.10$ is lower than their $0.50\pm0.12$ by about $1.4\sigma$, assuming independent uncertainties. The Nlevels SFH yields similar attenuation estimates. Thus, the largest discrepancy in attenuation is found for YD4, whereas the estimates for YD1 and YD7 are more consistent within their uncertainties.

Since both studies include FIR constraints, the differences cannot be attributed simply to the inclusion of ALMA data. \cite{hashimoto} used Bagpipes with a delayed \(\tau\) SFH and the \cite{calzetti} attenuation law, whereas our CIGALE models combine a delayed SFH with an additional recent star formation component and a modified CF00 attenuation prescription. In particular, our delayed SFH grid restricts the age of the main stellar component to 400–600 Myr, while allowing a recent component contributing up to 10\% of the formed stellar mass. Such a configuration can accommodate a substantial contribution from older stellar populations alongside more moderate recent star formation, potentially increasing the inferred stellar mass relative to the SFR averaged over the last 10 Myr. 

Indeed, our stellar-mass-to-SFR ratios are approximately 7–9 times higher than those reported by \cite{hashimoto} for YD1, YD4, and YD7. This suggests that the two analyses favour different balances between past and recent star formation. However, the individual stellar ages and SFH parameter ranges adopted by \cite{hashimoto} are not reported, preventing a direct comparison of the inferred stellar ages. Moreover, \cite{hashimoto} find that adopting a constant rather than a delayed SFH reduces their inferred SFRs by approximately a factor of two, illustrating the sensitivity of these estimates to the assumed SFH. Differences in attenuation prescriptions, stellar population models, and emission-line constraints may also contribute to the discrepancies. Therefore, while the adopted SFH and age priors provide a plausible explanation for part of the differences, their individual contributions cannot be isolated from the available results.

The comparison with Y1 provides a more pronounced difference. \cite{ma} report an SFR of $167\pm19 M_\odot \mathrm{yr}^{-1}$, whereas our JWST+ALMA fits give SFRs of $9\pm1$ and $16\pm1 M_\odot\mathrm{yr}^{-1}$ for the delayed and Nlevels SFHs, respectively. The corresponding differences are factors of about $19$ and $10$, or $1.27$ and $1.02$ dex. In contrast, the stellar mass estimates are much closer. \cite{ma} report $\log(M_\star/M_\odot)\simeq8.9$ after correcting for the lensing magnification of $\mu=1.2$, compared with $9.0\pm0.2$ and $8.3\pm0.2$ for our delayed and Nlevels SFHs, respectively. The literature value therefore lies between our two estimates.

Unlike our analysis, \cite{ma} did not include the ALMA continuum constraint. However, our comparison of the JWST-only and JWST+ALMA fits shows that the inferred SFR of Y1 changes only moderately when the ALMA data are added (Fig.~\ref{fig:results_sfh}). The large difference with \cite{ma} therefore cannot be explained by the absence of FIR information alone.

The ALMA continuum nevertheless provides an additional constraint on the obscured component of the star formation. For Y1, the observed Band 6 flux density is $S_\nu=(4.2\pm0.7)\times10^{-2}$ mJy, with a lensing magnification of $\mu=1.2$. Our energy-balance fits give $L_{\mathrm{IR}}\simeq2\times10^{37}$ W for the delayed SFH and $3\times10^{37}$ W for the Nlevels SFH. These values indicate a moderate obscured component, although the conversion between FIR emission and SFR depends on the assumed dust temperature, infrared SED, and fraction of unobscured star formation.

The attenuation prescription provides a quantitative difference between the two analyses. \cite{ma} obtain $A_V=0.92$, which corresponds to $A_{\mathrm{FUV}}\simeq2.3$ mag at 1530 $\AA$ when using the \cite{calzetti} attenuation law. In our fits, the corresponding values are $A_{\mathrm{FUV}}=1.20\pm0.13$ and $1.26\pm0.11$ mag for the delayed and Nlevels SFHs, respectively. These attenuation differences correspond to factors of approximately 2.8 and 2.6 in the dust correction of the UV luminosity, compared with the total factors of $\sim19$ and $\sim10$ separating our SFRs from the value reported by \cite{ma}. Differences in attenuation may therefore contribute to the SFR discrepancy but cannot fully explain it.

The remaining discrepancy may be partly related to differences in the assumed SFHs and stellar ages. \cite{ma} infer a very young formation age of \(4.76\) Myr for Y1 using an exponentially declining SFH, whereas our delayed SFH models include a main stellar component with an age restricted to 400–600 Myr and an additional recent star-formation component. This difference in the allowed stellar population histories may affect the relative contributions of past and recent star formation and consequently the inferred stellar masses and SFRs. However, the age range in our models is imposed by the adopted grid and does not represent an independent age measurement. Another important distinction concerns the SFR timescale: \cite{ma} report an instantaneous SFR, while our estimates are averaged over the last 10 Myr. This difference may also contribute to the discrepancy, although its impact depends on the recent SFH. Together with differences in the stellar population models, these effects may account for part of the remaining disagreement, but their individual contributions cannot be isolated from the available results.

\cite{harshan} also investigated Y1 using JWST and ALMA observations, combining spatially resolved photometric analysis with integrated SED fitting. Their Bagpipes fits, using double power-law and non-parametric SFHs, yield stellar masses of \(\log(M_\star/M_\odot)=8.88\pm0.08\) and \(8.90\pm0.07\), respectively. These values are consistent with our delayed SFH estimate (\(9.0\pm0.2\)) but higher than our Nlevels result (\(8.3\pm0.2\)). Their SFRs averaged over the last 10 Myr are also higher, at approximately \(69\) and \(83\ M_\odot\,\mathrm{yr}^{-1}\), compared with \(9\pm1\) and \(16\pm1\ M_\odot\,\mathrm{yr}^{-1}\) in our delayed and Nlevels fits, respectively. Similarly, their inferred attenuations ($A_V=0.59\pm0.09$ and $0.58\pm0.06$ mag) exceed our estimates ($0.34\pm0.09$ and $0.30\pm0.07$ mag for the delayed and Nlevels SFHs, respectively). Although the two studies adopt different gravitational magnifications (\(\mu=1.6\) and \(\mu=1.2\), respectively), this difference alone cannot account for the discrepancies in recent SFR. \cite{harshan} also identify three star-forming clumps, suggesting a complex assembly history associated with a merger. The differences between the integrated SED fitting results may reflect the adopted SFH and attenuation prescriptions, as well as the treatment of the galaxy's spatially complex stellar populations.

More generally, the comparison with previous studies shows that the differences in the inferred physical properties cannot be interpreted only in terms of the availability of FIR observations. For YD1, YD4, and YD7, both analyses include ALMA data, yet differences remain in the inferred stellar masses, SFRs, and attenuation. For Y1, the absence of FIR information in \cite{ma} contributes to the difference in the available constraints, but the comparison with our JWST-only and JWST+ALMA fits shows that it does not explain the large discrepancy in SFR. The choice of attenuation prescription, SFH, and stellar population model therefore needs to be considered when comparing physical properties derived from different SED-fitting analyses.

\section{Conclusions}

We investigated the impact of FIR constraints and SED-modelling assumptions on the inferred physical properties of four spectroscopically confirmed galaxies at $z\sim8$, combining JWST/NIRCam and NIRSpec observations with ALMA continuum measurements. Using CIGALE, we compared JWST-only and JWST+ALMA fits, delayed and non-parametric SFHs, and BC03 and BPASS stellar population models. We also investigated the shape of the dust attenuation curves and the relation between $A_{\mathrm{FUV}}/A_V$ and $A_V$. Our main results are:

\begin{itemize}

\item The choice of stellar population model has a limited impact on the inferred physical properties. BPASS generally gives stellar masses lower than BC03 by up to $\sim0.2$ dex, while the inferred attenuation and SFRs remain broadly consistent. The assumed SFH has a stronger effect, with stellar masses differing by up to $\sim0.7$ dex and substantial differences in the recent SFRs, whereas $A_V$ and the attenuation-curve slopes remain comparatively stable within their uncertainties.

\item The JWST+ALMA fits generally yield lower FUV attenuation and more moderate recent SFRs, particularly for YD4 and YD7. The attenuation estimates also have smaller Bayesian uncertainties than those obtained from the JWST-only fits for both SFH prescriptions. These results highlight the importance of FIR constraints in restricting the range of allowed combinations of recent star formation and dust attenuation.

\item We find a tendency for $A_{\mathrm{FUV}}/A_V$ to decrease with increasing $A_V$, corresponding to flatter effective attenuation curves at higher attenuation. This trend is recovered with both SFH prescriptions. Given the small sample size and the dependence of the ratio on $A_V$, we interpret this result as a tendency within our sample rather than evidence for a general relation. Within our adopted modelling framework, the mean attenuation curves lie below the diffuse ISM component of CF00 at wavelengths longer than the V band for all four galaxies. No clear dependence of these deviations on the adopted SFH prescription is found within the Bayesian uncertainties.

\end{itemize}

Overall, our results show that interpreting the physical properties of galaxies during the EoR requires combining observations across a broad wavelength range with flexible modelling approaches. FIR observations provide an important constraint on the dust energy budget, while the assumed SFH remains a significant source of uncertainty in the stellar masses and recent SFRs. Our results also highlight the relevance of exploring different attenuation-curve shapes, although the available observations do not allow us to distinguish between variations in intrinsic dust properties and differences in star-dust geometry. Larger samples combining JWST spectroscopy with ALMA and other FIR observations are essential to better constrain the attenuation properties of early galaxies and investigate how the build-up of dust, the growth of stellar populations, and the spatial distribution of star formation evolved during the first billion years of cosmic history.

\begin{acknowledgements}

The authors would like to thank Yoshi Fudamoto and Takuya Hashimoto for kindly sharing the measurements of YD1, YD4, and YD7 used in \cite{hashimoto}. Lise-Marie Seillé gratefully acknowledges support from the Initiative d’excellence A*Midex (doctoral grant AMX-21-HAN-01). 

\end{acknowledgements}

\bibliographystyle{aa}
\bibliography{aa63421-26.bib}

\onecolumn
\begin{appendix}

\section{Best-fitting SEDs of the sample galaxies\label{sec:appendix}}

\begin{figure*}[hbt!]
\centering
\begin{subfigure}{.41\linewidth}
  \centering
  \includegraphics[width=\textwidth]{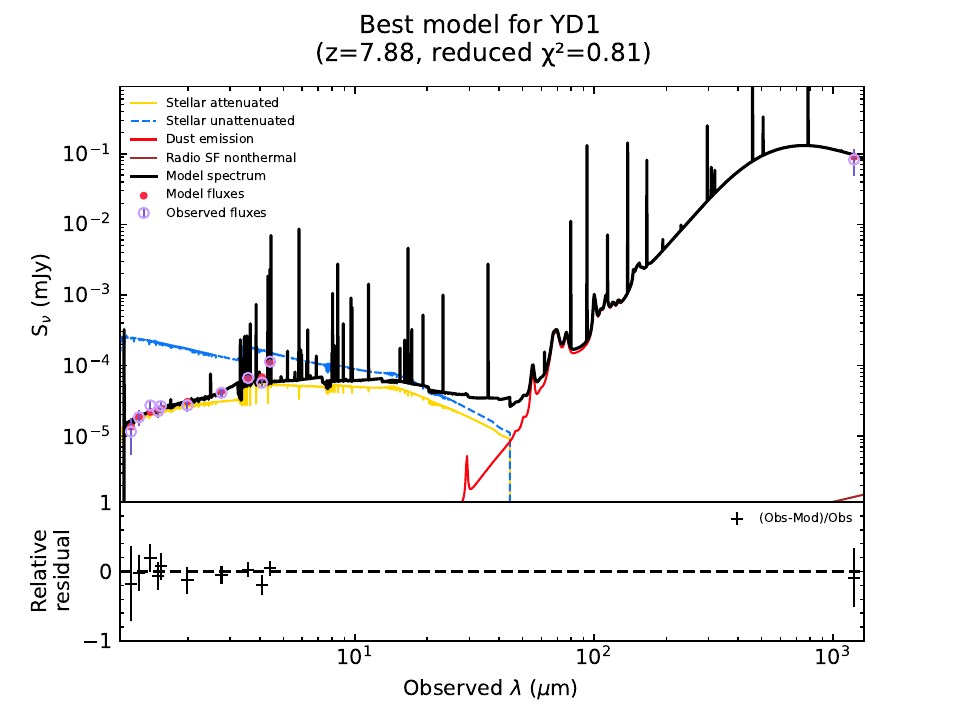}
\end{subfigure}%
\begin{subfigure}{.41\linewidth}
  \centering
  \includegraphics[width=\textwidth]{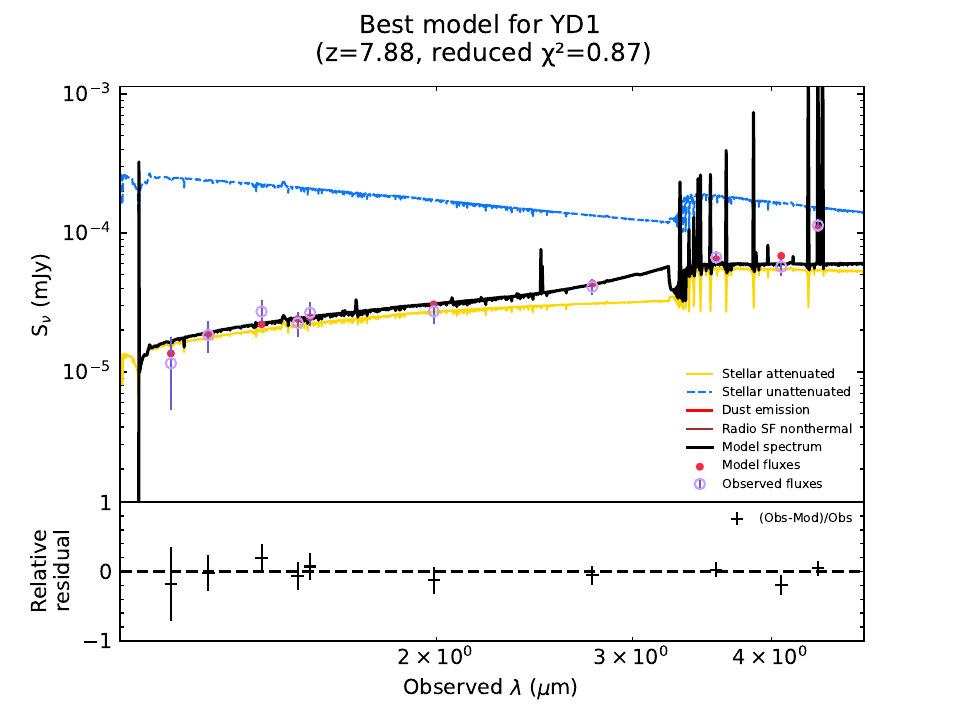}
  \end{subfigure}
  \begin{subfigure}{.41\linewidth}
  \centering
  \includegraphics[width=\textwidth]{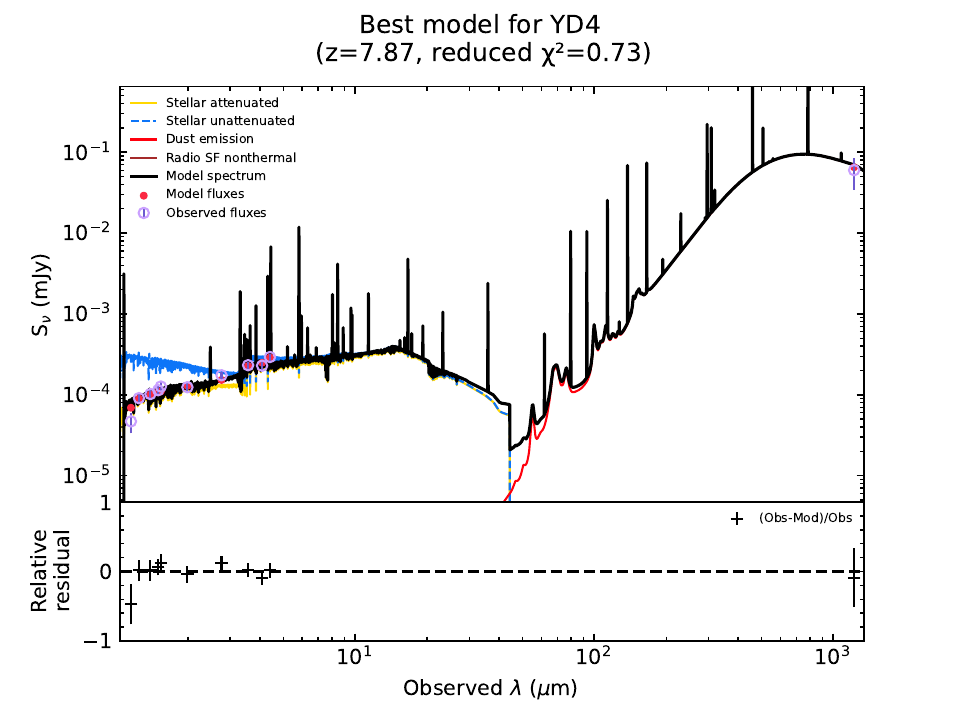}
\end{subfigure}%
\begin{subfigure}{.41\linewidth}
  \centering
  \includegraphics[width=\textwidth]{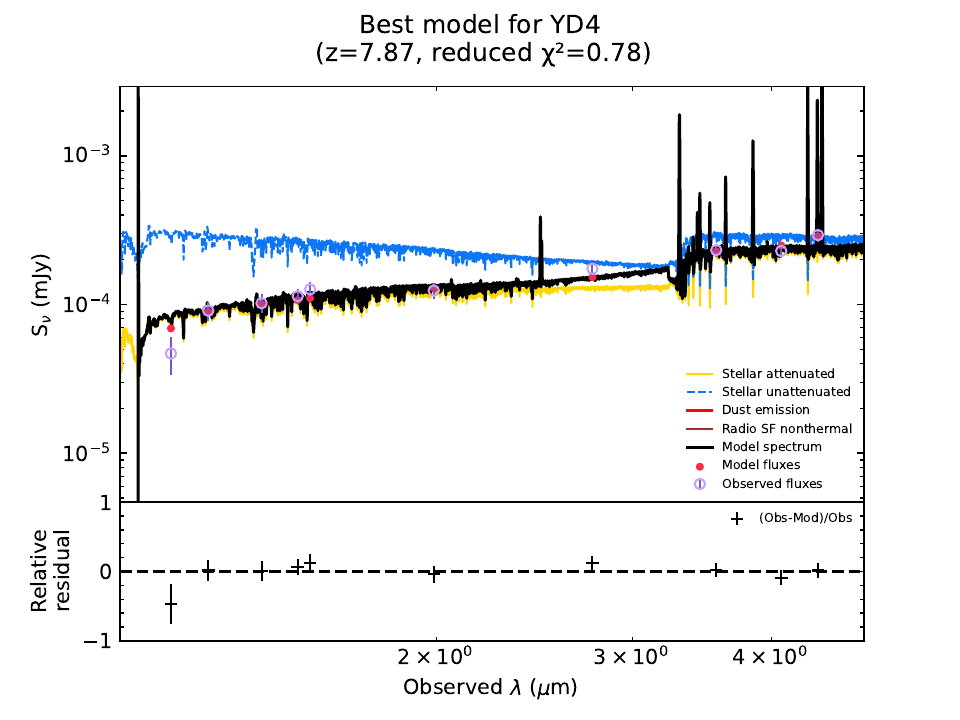}
  \end{subfigure}
  \begin{subfigure}{.41\linewidth}
  \centering
  \includegraphics[width=\textwidth]{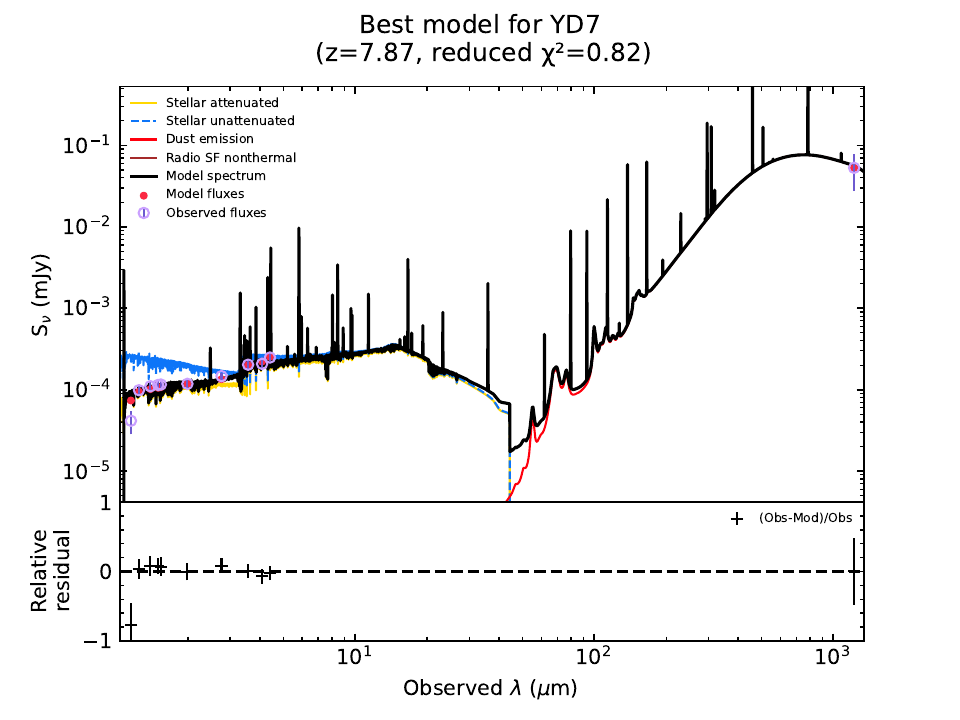}
\end{subfigure}%
\begin{subfigure}{.41\linewidth}
  \centering
  \includegraphics[width=\textwidth]{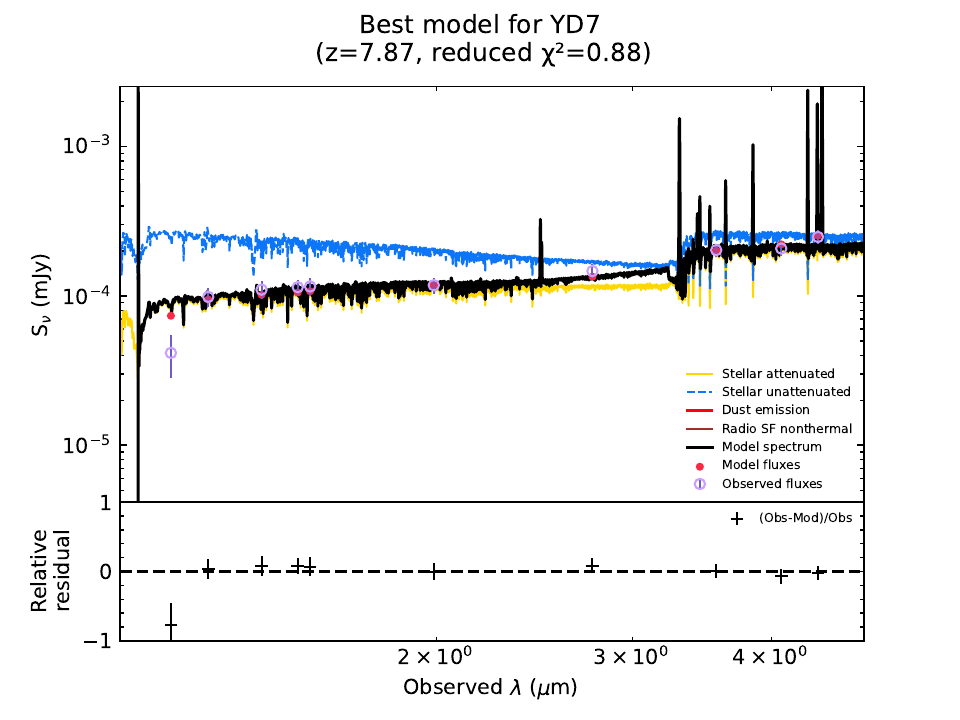}
  \end{subfigure}
  \begin{subfigure}{.41\linewidth}
  \centering
  \includegraphics[width=\textwidth]{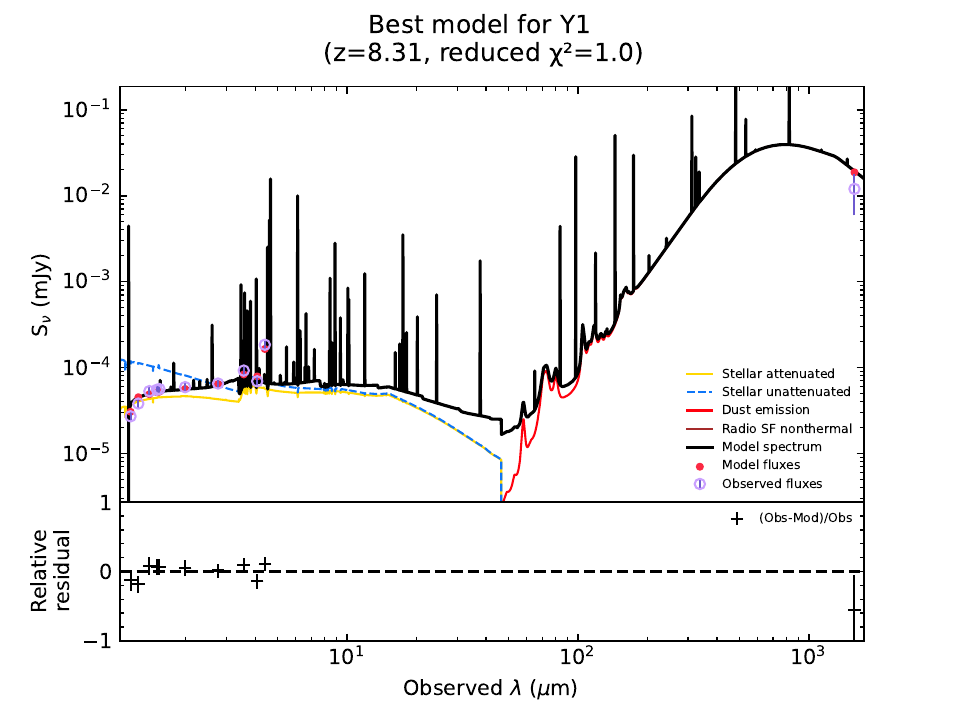}
\end{subfigure}%
\begin{subfigure}{.41\linewidth}
  \centering
  \includegraphics[width=\textwidth]{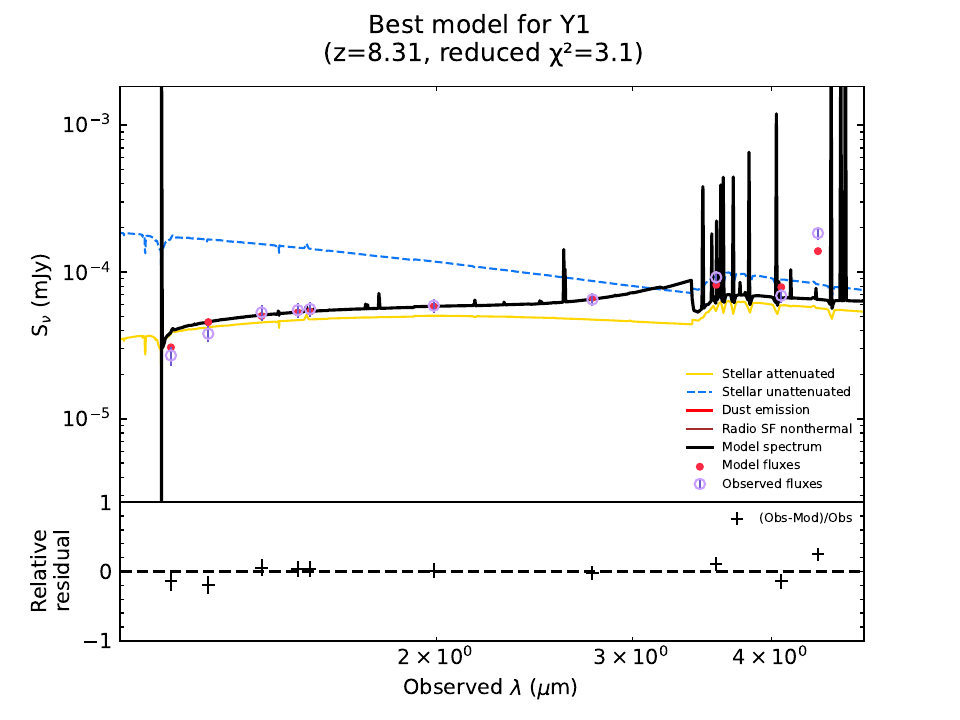}
  \end{subfigure}
\caption{Best-fitting SEDs obtained with the delayed SFH prescription, with ALMA data (left) and without ALMA data (right).}
\label{fig:seds}
\end{figure*}

\begin{figure*}[hbt!]\ContinuedFloat
\centering
\begin{subfigure}{.41\linewidth}
  \centering
  \includegraphics[width=\textwidth]{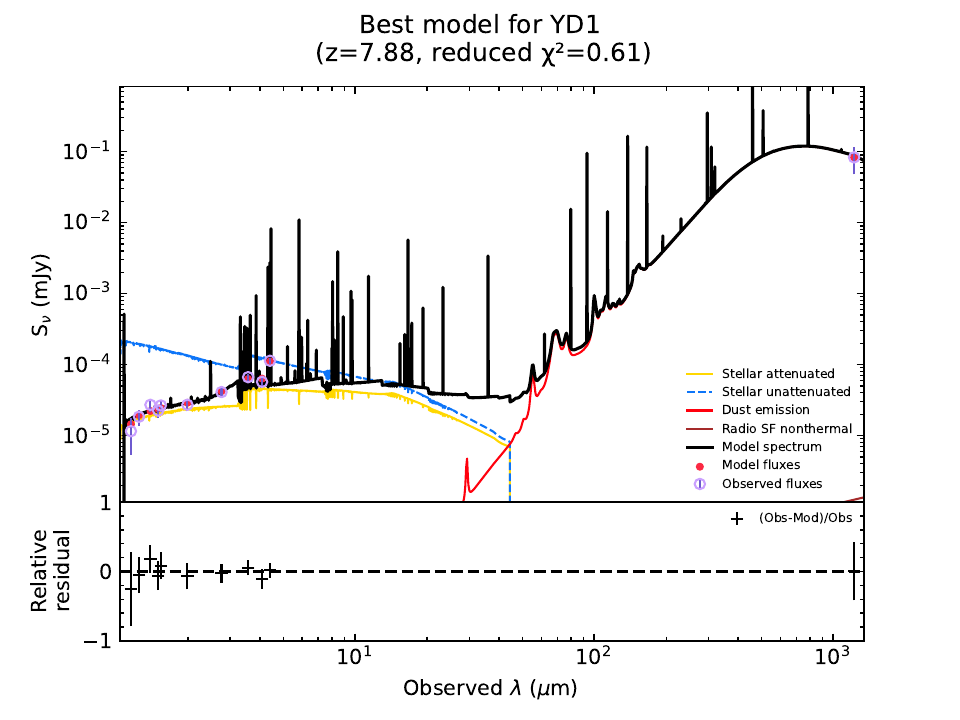}
\end{subfigure}%
\begin{subfigure}{.41\linewidth}
  \centering
  \includegraphics[width=\textwidth]{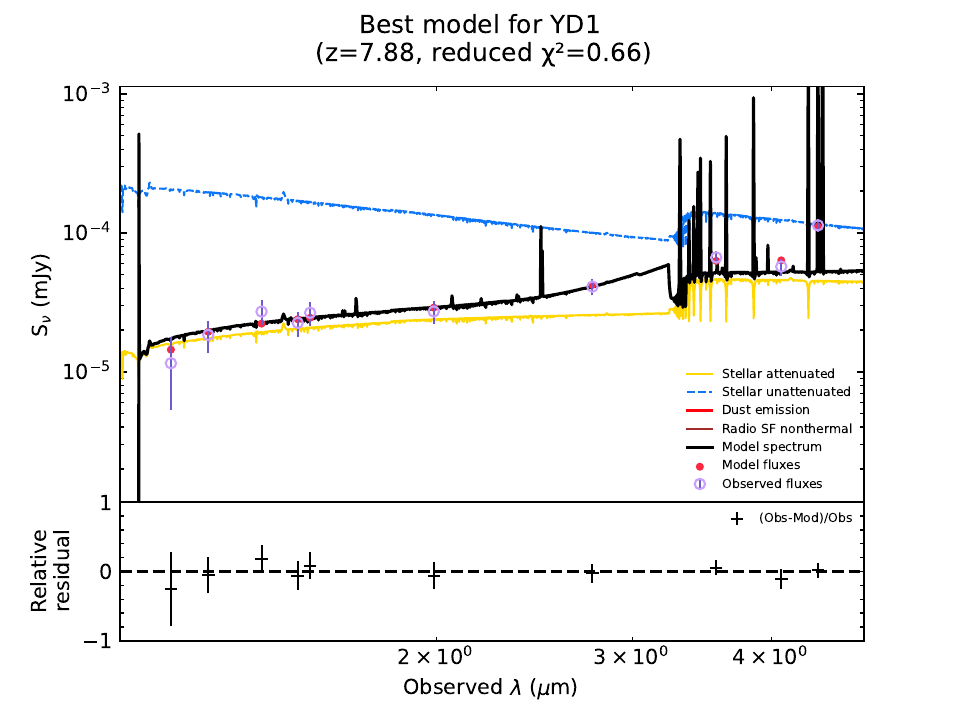}
  \end{subfigure}
  \begin{subfigure}{.41\linewidth}
  \centering
  \includegraphics[width=\textwidth]{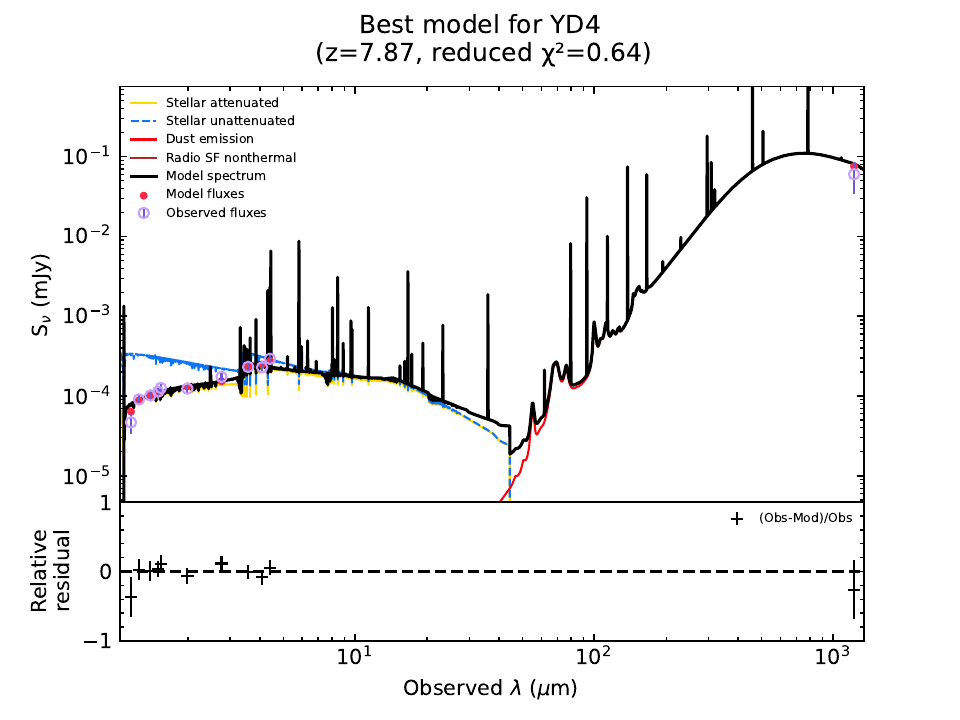}
\end{subfigure}%
\begin{subfigure}{.41\linewidth}
  \centering
  \includegraphics[width=\textwidth]{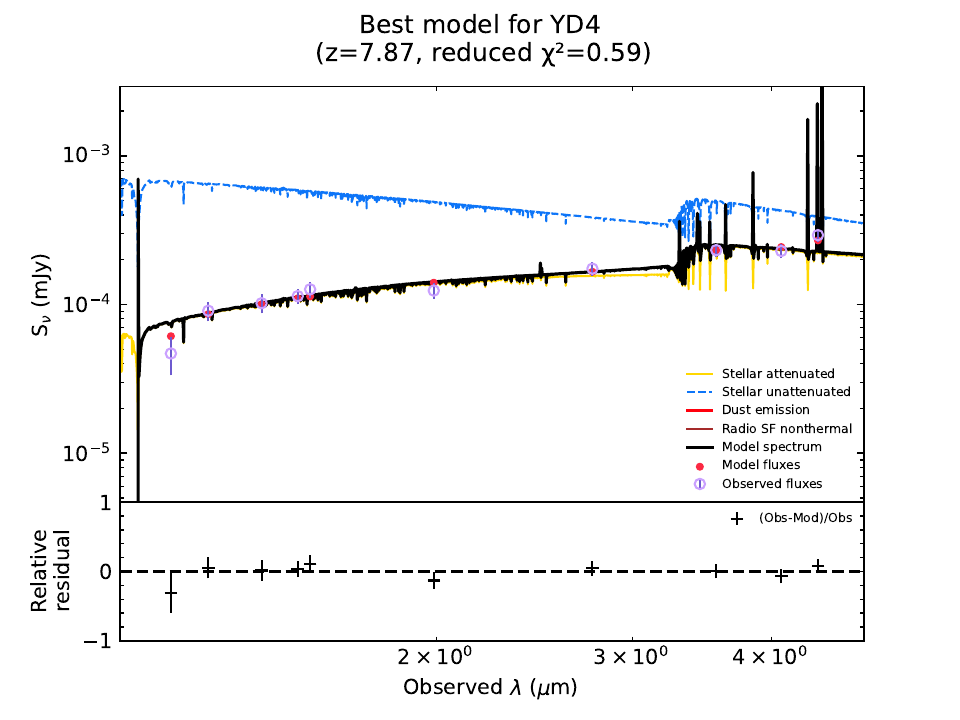}
  \end{subfigure}
  \begin{subfigure}{.41\linewidth}
  \centering
  \includegraphics[width=\textwidth]{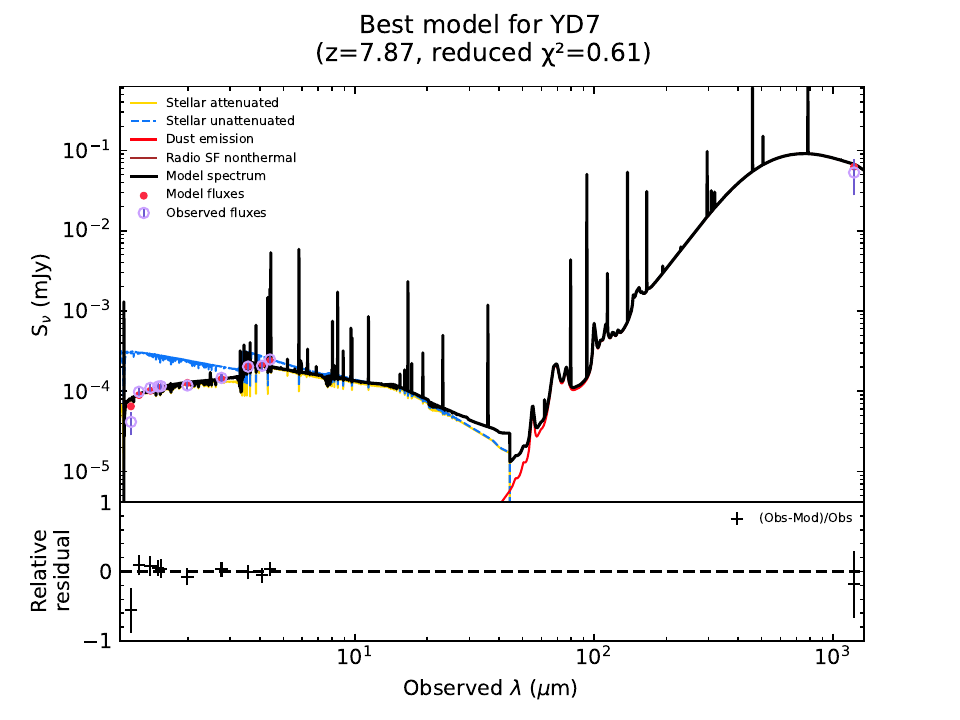}
\end{subfigure}%
\begin{subfigure}{.41\linewidth}
  \centering
  \includegraphics[width=\textwidth]{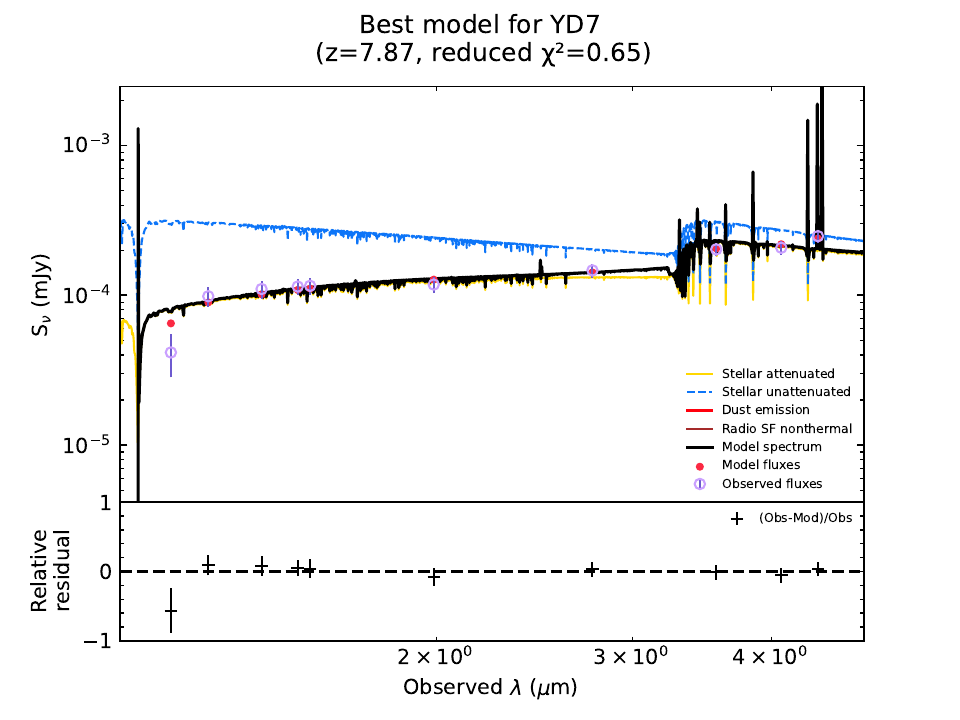}
  \end{subfigure}
  \begin{subfigure}{.41\linewidth}
  \centering
  \includegraphics[width=\textwidth]{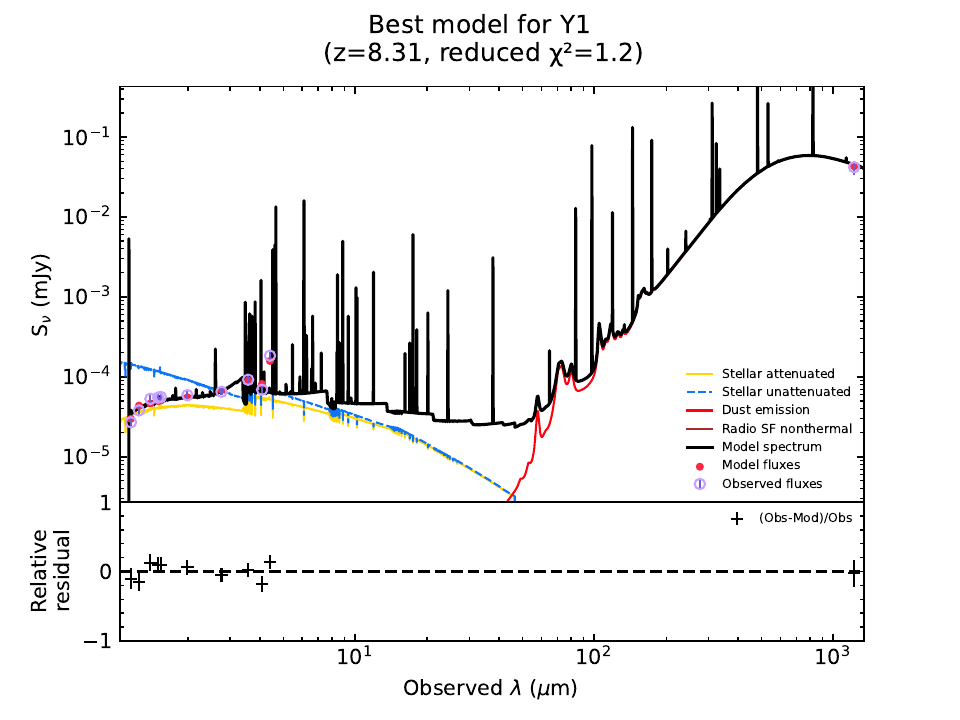}
\end{subfigure}%
\begin{subfigure}{.41\linewidth}
  \centering
  \includegraphics[width=\textwidth]{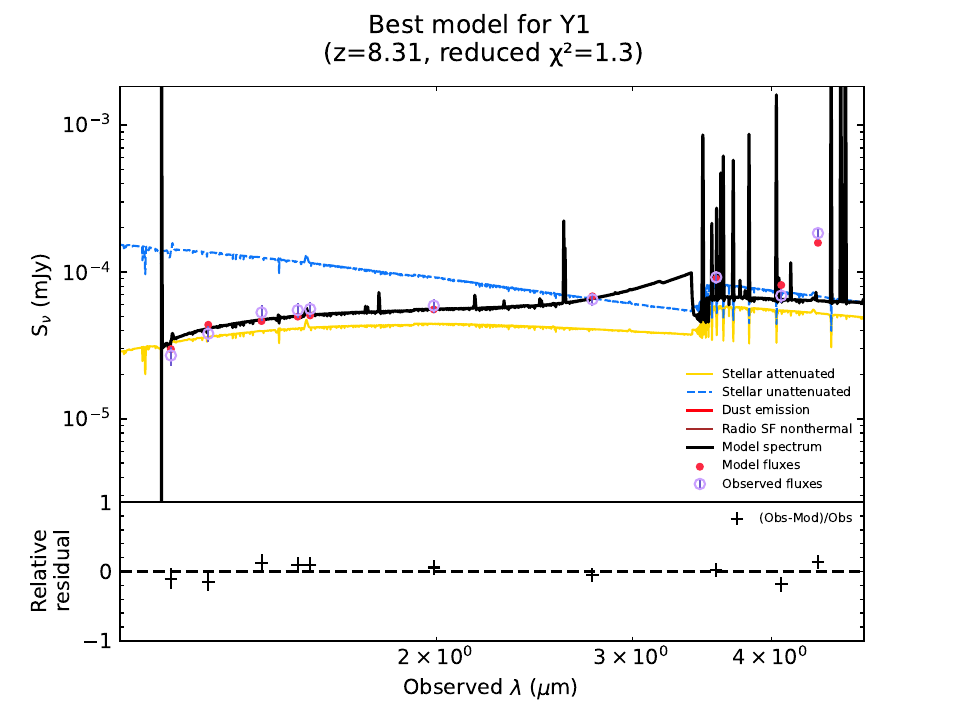}
  \end{subfigure}
\caption{Best-fitting SEDs obtained with the Nlevels SFH prescription, with ALMA data (left) and without ALMA data (right).}
\end{figure*}

\clearpage

\section{Characteristics of the sample and fits\label{sec:appendix2}}

\begin{table}[ht]
\caption{Characteristics of the objects.}
\centering
\begin{tabular}{|c|c|c|c|c|}
\hline
  \multicolumn{1}{|c|}{} &
  \multicolumn{1}{c|}{YD1} &
  \multicolumn{1}{c|}{YD4} &
  \multicolumn{1}{c|}{YD7} & 
  \multicolumn{1}{c|}{Y1}\\
\hline
Redshift & 7.88 & 7.87 &  7.87 & 8.31\\
Magnification & 2.0 & 2.0 &  2.0 & 1.2\\
F115W & 1.2 $\pm$ 0.6 & 4.7 $\pm$ 1.3 &  4.2 $\pm$ 1.3 & 2.7 $\pm$ 0.3\\
F125W & 1.8 $\pm$ 0.4 & 9.1 $\pm$ 1.1 &  9.9 $\pm$ 1.1 & 3.8 $\pm$ 0.3\\
F140W & 2.7 $\pm$ 0.5 & 10.0 $\pm$ 1.1 &  11.0 $\pm$ 1.1 & 5.3 $\pm$ 0.4\\
F150W & 2.3 $\pm$ 0.4 & 11.0 $\pm$ 0.7 &  11.0 $\pm$ 0.7 & 5.5 $\pm$ 0.3\\
F160W & 2.7 $\pm$ 0.5 & 13.0 $\pm$ 1.0 &  12.0 $\pm$ 1.0 & 5.6 $\pm$ 0.3\\
F200W & 2.7 $\pm$ 0.5 & 12.0 $\pm$ 0.9 &  12.0 $\pm$ 0.9 & 5.9 $\pm$ 0.3 \\
F277W & 4.1 $\pm$ 0.4 & 17.0 $\pm$ 0.6 &  15.0 $\pm$ 0.6 & 6.5 $\pm$ 1.0\\
F356W & 6.7 $\pm$ 0.3 & 23.0 $\pm$ 0.5 &  20.0 $\pm$ 0.5 & 9.2 $\pm$ 0.2\\
F410M & 5.7 $\pm$ 0.5 & 23.0 $\pm$ 0.8 &  21.0 $\pm$ 0.8 & 6.9 $\pm$ 0.3\\
F444W & 11.0 $\pm$ 0.5 & 29.0 $\pm$ 0.9 &  25.0 $\pm$ 0.9 & 18.0 $\pm$ 1.0\\
ALMA Band 6 & 8300 $\pm$ 3400 & 6000 $\pm$ 2500 &  5300 $\pm$ 2500 & 4200 $\pm$ 700 \\
EW [O II]3727 & ... & ... &  ... & 12.6 $\pm$ 4.0\\
EW [O III]4959 & ... & ... &  ... & 47.5 $\pm$ 17.0\\
EW [O III]5007 & 145.0 $\pm$ 19.0 & 122.0 $\pm$ 20.0 &  113.0 $\pm$ 17.0 & 121.6 $\pm$ 19.5\\
Symbol & $\bullet$ & $\blacklozenge$ & $\blacksquare$ & $\star$ \\
\hline\end{tabular}
\tablefoot{Observed fluxes and EWs used in this study.
Fluxes are expressed in $10^{-5}$\,mJy and EWs in nm.}
\label{sample_charac}
\end{table}

\begin{table}[ht]
\caption{CIGALE modules and input parameters.}
\centering
\begin{tabular}{l r r}
\hline
\hline
  \multicolumn{1}{c}{Parameter} &
  \multicolumn{1}{c}{ Symbol} &
  \multicolumn{1}{c}{Range}
  \\
\hline
\multicolumn{1}{c}{Delayed SFH}\\
\hline
  Age of the main population & $age_{\mathrm{main}}$ & 400 to 600, step 50\\
  E-folding timescale of the delayed SFH & $\tau_{\mathrm{main}}$ & 100 to 1000, step 225 \\
  Age of the burst & $age_{\mathrm{burst}}$ & 5, 50, 100\\
  Burst stellar mass fraction & $f_{\mathrm{burst}}$ & 0.005, 0.01, 0.05, 0.1\\
  \hline
\multicolumn{1}{c}{Non-parametric SFH}\\
\hline
Age of the oldest population & $age$ & 600\\
Number of bins & $N_{bins}$ & 8\\
Age of the first bin & $age_{1stbin}$ & 10\\
  \hline
\multicolumn{1}{c}{Stellar population}\\
\hline
Stellar metallicity & $Z_\star$ & 0.00001, 0.0001, 0.004\\
\hline
\multicolumn{1}{c}{Nebular emission}\\
\hline
 Ionisation parameter & $\log U$ & -1.5 to -2.5, step 0.2\\
Nebular gas metallicity & $Z_{\mathrm{gas}}$ & 0.005, 0.011, 0.02\\
\hline
\multicolumn{1}{c}{Dust attenuation}\\
\hline
  V-band attenuation in the ISM & $A_\mathrm{V}^{\mathrm{ISM}}$ & 0.0 to 1.5, step 0.1\\
  $A_\mathrm{V}^{\mathrm{ISM}}$ / ($A_\mathrm{V}^{\mathrm{ISM}}$ + $A_\mathrm{V}^{\mathrm{BC}}$) & $\mu$ & 0.4 to 0.9, step 0.1\\
  Power-law slope of dust attenuation in the BCs & $n^{\mathrm{BC}}$ & -0.7, -1.0, -1.3\\
  Power-law slope of dust attenuation in the ISM & $n^{\mathrm{ISM}}$ & -0.7, -1.0, -1.3\\
\hline
\hline
\end{tabular}
\tablefoot{Ages are given in Myr. The stellar and nebular metallicities, \(Z_\star\) and \(Z_{\mathrm{gas}}\), are expressed as absolute mass fractions of elements heavier than helium, rather than in solar units. They were treated as independent parameters in the SED fitting, without imposing \(Z_\star=Z_{\mathrm{gas}}\).}
\label{SED_param}
\end{table}

\begin{figure}[htbp]
    \begin{minipage}{0.48\textwidth}
        \centering
        \includegraphics[width=\linewidth]{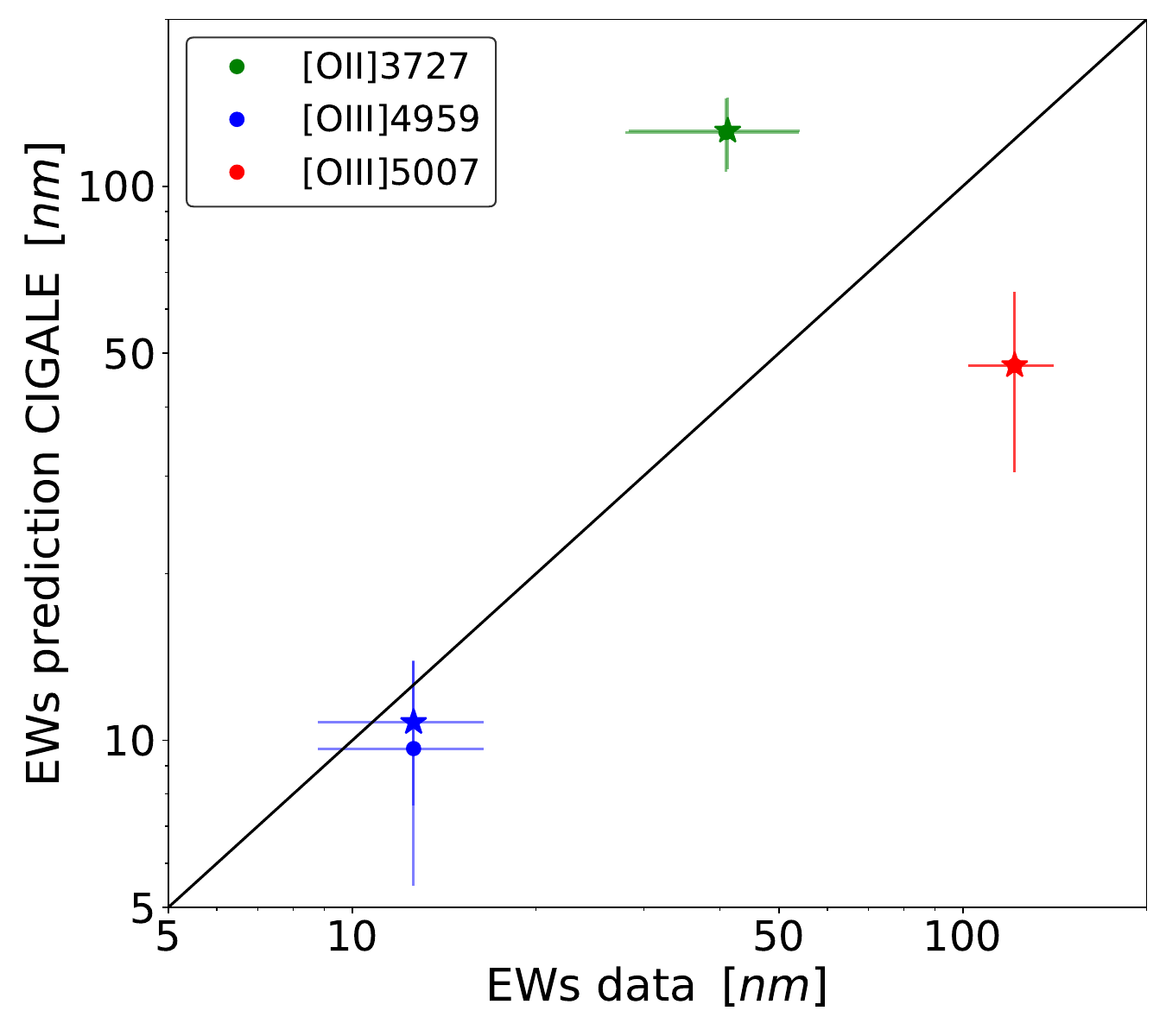}
        \caption{Comparison of the observed EWs with those predicted by the JWST+ALMA fits. Filled circles represent the delayed SFH fits, and stars represent the Nlevels SFH fits.}
        \label{fig:ews}
    \end{minipage}
\end{figure}

\end{appendix}
\end{document}